\documentclass[11pt]{article}

\usepackage[utf8]{inputenc}
\usepackage{arxiv}
\usepackage{amsmath,mathtools}
\usepackage{bm}
\usepackage{graphicx}
\usepackage{subcaption}
\usepackage{booktabs}
\usepackage{array}
\usepackage{siunitx}
\usepackage{xcolor}
\usepackage{url}
\usepackage[most]{tcolorbox}
\usepackage[expansion=false]{microtype}
\usepackage{helvet}
\usepackage{courier}
\usepackage{enumitem}
\usepackage{float}
\usepackage[numbers,sort&compress]{natbib}
\usepackage[colorlinks=true,linkcolor=blue!60!black,citecolor=blue!60!black,urlcolor=blue!60!black]{hyperref}
\usepackage[capitalise,noabbrev]{cleveref}

\graphicspath{{figures/}}
\definecolor{draftred}{RGB}{190,0,0}

\newtcolorbox{draftbox}[1][]{breakable,enhanced,colback=red!4,colframe=draftred,
  boxrule=0.6pt,arc=1pt,left=4pt,right=4pt,top=3pt,bottom=3pt,
  fonttitle=\bfseries,coltitle=draftred,colbacktitle=red!8,title=#1}

\newcommand{\nhalf}{N_{1/2}}
\newcommand{\lhalf}{\ell_{1/2}}
\newcommand{\Kn}{\mathrm{Kn}}
\newcommand{\Knc}{\mathrm{Kn}_c}
\newcommand{\FI}{\bm{F}_{\mathrm{I}}}
\newcommand{\FII}{\bm{F}_{\mathrm{II}}}
\newcommand{\tc}{t_c}
\newcommand{\pN}{p_{\mathrm{N}}}
\newcommand{\DCJ}{D_{\mathrm{CJ}}}
\newcommand{\cfg}[1]{\textsf{#1}}

\title{A systematic assessment of the lattice Boltzmann flux solver with face-local gating as a scheme for flame acceleration, detonation and deflagration-to-detonation transition.\\[4pt] \large Part I: one-dimensional detonation dynamics and inviscid detonations}
\shorttitle{Face-gated LBFS for flame acceleration, detonation and DDT --- Part I}

\author{%
  \underline{Karthik Thyagarajan}\thanks{Corresponding author.} \\
  Strawhat CFD \\
  \texttt{kthyagarajan@strawhatcfd.com} \\
  \and
  Josu\'e Melguizo-Gavilanes \\
  TU Delft, Shell \\
}
\date{October 2026}

\begin{document}
\maketitle

\begin{abstract}
The one-dimensional dynamics of a detonation described by the one-step
irreversible Arrhenius model are computed with a finite-volume lattice
Boltzmann flux solver, second order in space and forward Euler in time, in
which the blend between the non-dissipative equilibrium flux and the
dissipative free-streaming flux is set at each cell face by a binary
non-equilibrium gate evaluated from the two reconstructed states, without
the reduction over neighbouring cells of the established switch. The paper
makes two points. The first is why a kinetic flux: its equilibrium branch is
stable at a shock when used alone, which is the property that permits a
face-local gate, and the Riemann-solver analogue of the same construction is
not. The second is how much resolution the gate buys. With eight cells per
half-reaction length, against the 20 of the shock-fitted reference and the
40--128 of published shock-capturing calculations, the stability boundary is
recovered to $0.13$ in activation energy, the period-doubling cascade
through period-8, and every regime of the nonlinear-dynamics
reference period-1 to period-8 cycles, noisy limit cycles, the period-3
window and chaos with shock-pressure envelopes within \SI{5}{\percent} and
attractor dimensions within $0.2$ of unity; the pulsation period is
\SI{9}{\percent} long at this resolution and converges at second order. A
controlled comparison in which only the support of the sensor is changed
shows that the gain at marginal resolution comes from the support, not from
the flux. Inert verification against HLLC, and a two-dimensional cellular
hydrogen--oxygen detonation computed with the same scheme at four cells per
half-reaction length, propagating within \SI{5}{\percent} of the
Chapman--Jouguet speed, with a median cell width within \SI{20}{\percent} of the same model measured
the same way at two and a half times the resolution, a positive indication for the feasibility of the scheme.
\end{abstract}

\keywords{detonation $\cdot$ bifurcation $\cdot$ lattice Boltzmann flux solver
$\cdot$ kinetic schemes $\cdot$ numerical dissipation $\cdot$ shock sensor}

\section{Introduction}
\label{sec:intro}

The numerical prediction of flame acceleration and deflagration-to-detonation
transition at the scale of industrial hazard assessment \citep{Ciccarelli2008}
requires one scheme that is non-dissipative where the flow is smooth---in the
flame, in the acoustic field and in the reaction zone behind a detonation
shock---and robust at the shocks, on the coarse, adaptively refined meshes
that the scale imposes. This paper is the first part of a systematic
assessment of one candidate, a lattice Boltzmann flux solver whose artificial
dissipation is switched by a face-local non-equilibrium gate, on the problem
where the reference dynamics are known most precisely and the effect of
numerical dissipation can be isolated: the inviscid one-dimensional
detonation of the one-step Arrhenius model.

A detonation is a shock-induced combustion wave in which the energy released
in the reaction zone sustains the leading shock; over most of the parameter
range of practical interest the coupling is unstable, and the pulsating,
cellular and spinning structures that result are the features by which
detonations are characterised \citep{FickettDavis1979,Shepherd2009}. The
computed form of these features is known to be set by the mesh as much as by
the model. Tsuboi, Eto \&
Hayashi \citep{Tsuboi2007} report that the fine structure of a spinning
hydrogen--air detonation could not be resolved on grids of order
\SI{e-6}{\metre}; Deiterding \citep{Deiterding2009} notes a strong
dependence of inviscid detonation calculations on mesh spacing; Powers
\citep{Powers2006} observes that two-dimensional cellular patterns computed
with the reactive Euler equations remain grid-dependent at resolutions at
which the reactive Navier--Stokes calculations have converged; and Powers \&
Paolucci \citep{PowersPaolucci2005} and Al-Khateeb, Powers \& Paolucci
\citep{AlKhateeb2010} show that a verified prediction must resolve the finest
of the five decades of length scale a hydrogen--air detonation spans.
Numerical dissipation, rather than the model equations, often determines the
computed dynamics.

The paper makes two points. The first is why a kinetic flux: the lattice
Boltzmann flux solver supplies a non-dissipative branch that is stable at a
shock when used alone, so that a face-local gate can confine the dissipative
branch to the faces containing the shock, whereas a Riemann-solver blend built
on the same principle is not stable (\cref{sec:ungated}). The second is how
much resolution the gate buys: the known one-dimensional dynamics of the
one-step model---the stability boundary, the period-doubling cascade, the
attractors and their dimensions---are reproduced at eight cells per
half-reaction length, against the 20 of the shock-fitted reference and the
40--128 of the shock-capturing calculations reviewed below, and every
quantity is reported with its error at every resolution computed
(\cref{tab:summary}), so that the resolution required for a given purpose can
be read from one table. A controlled comparison attributes the gain at
marginal resolution to the support of the sensor (\cref{sec:attribution}).
A two-dimensional cellular detonation is shown as a demonstration, not as a
validation. The calculations were performed with KRAFT, a finite-volume
framework written against the C++ standard parallel algorithms
(\cref{sec:kraft}).

The one-step Arrhenius model, which admits a single reaction length scale,
has served as the standard setting in which the effect of numerical
dissipation on detonation dynamics can be isolated. Its linear stability was
treated by Erpenbeck \citep{Erpenbeck1964} and reduced to a normal-mode
shooting method by Lee \& Stewart \citep{LeeStewart1990}, who located the
neutral stability boundary of the inviscid model at an activation energy
$E_0=25.26$; Sharpe \citep{Sharpe1997} reviews the linear theory. The
nonlinear development of the instability was studied by Bourlioux, Majda \&
Roytburd \citep{Bourlioux1991}, and the sequence of period-doubling
bifurcations by which the pulsation becomes chaotic was mapped by Sharpe \&
Falle \citep{SharpeFalle2000} and by Ng \emph{et al.} \citep{Ng2005}. Henrick,
Aslam \& Powers \citep{Henrick2006} subsequently determined the bifurcation
points with a fifth-order shock-fitting method, in which the leading shock is
a moving boundary of the computational domain and artificial viscosity is
essentially absent; their values, reproduced in \cref{tab:reference}, converge
on Feigenbaum's constant \citep{Feigenbaum1979} and constitute the reference
against which shock-capturing calculations of the same problem are judged.
Romick, Aslam \& Powers \citep{Romick2012} extended the study to the reactive
Navier--Stokes equations and showed that physical diffusion delays the onset
of instability and that the inviscid model becomes ill-posed in the sense that
its resolution requirement tends to infinity for high-period states.

The resolution required of shock-capturing schemes on this problem is well
documented. Henrick \emph{et al.} \citep{Henrick2006} report that at
$E=27.82$, where shock fitting with 20 points per half-reaction length yields
a period-8 pulsation, shock capturing at 40 points yields period-4; Romick
\emph{et al.} \citep{Romick2012}, in agreement with Sharpe \& Falle
\citep{SharpeFalle2000}, find that more than 80 points are required in this
regime. Two mechanisms contribute. Quirk \citep{Quirk1994} showed that a shock
moving slowly across a mesh generates low-frequency noise in any capturing
scheme, which in a marginally stable detonation competes with the physical
instability and biases the onset downward; the artificial viscosity that
stabilises the captured shock is simultaneously present in the reaction zone,
where it damps the acoustic feedback that drives the pulsation and biases the
onset upward. The usual response is to raise the formal order of the
discretisation. This is effective but costly, because the stencil width, halo
depth and coarse--fine-interface complexity that accompany higher order are
the binding constraints for the adaptive, accelerator-based calculations
required at the scale of engineering hazard assessment
\citep{Ciccarelli2008}. Romick \emph{et al.} \citep{Romick2012} also note that,
once physical diffusion is resolved, a sixth-order central scheme performs as
well as a weighted essentially non-oscillatory scheme, which suggests that the
distribution of numerical dissipation between the shock and the reaction zone
matters more than its formal order.

Kinetic schemes offer a different control over that distribution. In a flux
formed from moments of a particle distribution, the contribution of the local
equilibrium reproduces the Euler flux and carries no upwind dissipation,
whereas the contribution of the departure from equilibrium supplies the
dissipation and is parameterised by a local Knudsen number; Xu \citep{Xu2001}
made this connection explicit for the gas-kinetic BGK scheme. The lattice
Boltzmann flux solver (LBFS) of Yang, Shu \& Wu \citep{YangShuWu2016} realises
the separation discretely: at each cell face a single non-free-parameter D1Q4
equilibrium furnishes both an equilibrium flux, which is non-dissipative, and
a free-streaming flux, which is dissipative at the level of a kinetic
flux-vector splitting, and the two are blended by a switch function. The
method has been extended to multicomponent reacting flow by Yang \emph{et al.}
\citep{Yang2019} and to hypersonic fluid--thermal--structural coupling by Li
\emph{et al.} \citep{Li2020}; finite-difference lattice Boltzmann methods have been
applied to detonation by Yan \emph{et al.} \citep{Yan2013} and, in a hybrid
form, by Wissocq \emph{et al.} \citep{Wissocq2023}. Both retain a fixed lattice and a collide-and-stream structure, and are therefore tied to uniform Cartesian meshes; neither has been applied to the one-step bifurcation problem.
In the established LBFS
the switch is a graded function of the pressure and temperature jumps at the
face (Ref.~\citep{Li2020}, Eq.~30; Ref.~\citep{Yang2019}, Eq.~43), reduced
over the faces of both adjacent cells before use (Ref.~\citep{Yang2019},
Eqs.~39--41), so that the dissipation applied at any face is inherited from
the largest jump on either neighbouring cell. Yang
\emph{et al.} \citep{Yang2019} record that with this construction ``the
numerical dissipation is still too large in the smooth region'' and that the
method ``has a high requirement for grid quality''.

A separate line of work in the standard lattice Boltzmann literature uses the local
departure from equilibrium itself as a sensor. Thorimbert \emph{et al.}
\citep{Thorimbert2022} introduced a population-based non-equilibrium indicator
as a mesh-refinement criterion; indicators of this kind have been used to
stabilise compressible lattice Boltzmann schemes in the supersonic regime
\citep{Latt2020,CoreixasLatt2020}; and Thyagarajan \emph{et al.}
\citep{Thyagarajan2023} reformulated the indicator in moment space and used a
piecewise-constant function of it to raise the viscosities locally wherever
the non-equilibrium content exceeded a threshold. These sensors are nodal,
because the populations live at nodes. In a finite-volume flux solver the
corresponding quantity is a face quantity, and the two reconstructed states at
a face suffice to evaluate it.

The plan of the paper is as follows. \Cref{sec:formulation} states the
model, the reference solution and the computational protocol, including the
single criterion by which the stability boundary is measured.
\Cref{sec:method} describes the discretisation, the two branches of the
kinetic flux, the gate, the configurations compared throughout and the
implementation. \Cref{sec:verif} verifies the scheme on inert problems with
exact solutions and measures its numerical diffusivity against HLLC.
\Cref{sec:results} presents the detonation results, each subsection headed by
its finding, and closes with the summary table of error against resolution.
\Cref{sec:twod} shows the two-dimensional demonstration. \Cref{sec:discussion}
discusses the origin of the gains, their cost, the limitations of the study
and the parts of the programme that follow. Checks on the protocol, the
provenance of every number and the nonlinear-dynamics figures are collected
in the appendices.

\section{Formulation}
\label{sec:formulation}

\subsection{Mathematical model}
\label{sec:model}

The one-dimensional reactive Euler equations are solved in the laboratory
frame,
\begin{equation}
\begin{aligned}
  \partial_t \rho          &+ \partial_x (\rho u)              = 0,\\
  \partial_t (\rho u)      &+ \partial_x (\rho u^2 + p)        = 0,\\
  \partial_t (\rho E)      &+ \partial_x \big((\rho E + p)u\big) = 0,\\
  \partial_t (\rho\lambda) &+ \partial_x (\rho\lambda u)       = \rho\,\dot\omega,
\end{aligned}
\label{eq:euler}
\end{equation}
for a calorically perfect ideal gas, $p=\rho RT$, with specific total energy
$E=p/((\gamma-1)\rho)+u^2/2-q\lambda$, where $\lambda\in[0,1]$ is the reaction
progress variable and $q$ the heat release. The single irreversible reaction
$\mathrm{A}\to\mathrm{B}$ proceeds at the rate
$\dot\omega=A(1-\lambda)\exp(-\tilde E/(RT))$. Following
Refs.~\citep{Henrick2006,Romick2012}, $\gamma=6/5$,
$c_p=\SI{1000}{\joule\per\kilo\gram\per\kelvin}$
($R=\SI{166.667}{\joule\per\kilo\gram\per\kelvin}$),
$\rho_0=\SI{1}{\kilo\gram\per\metre\cubed}$, $P_0=\SI{101325}{\pascal}$
($T_0=\SI{607.95}{\kelvin}$) and
$q=50\,P_0/\rho_0=\SI{5.06625e6}{\metre\squared\per\second\squared}$. The
Chapman--Jouguet velocity,
\begin{equation}
  \DCJ = \Big[\frac{\gamma P_0}{\rho_0} + \frac{(\gamma^2-1)q}{2}\Big]^{1/2}
       + \Big[\frac{(\gamma^2-1)q}{2}\Big]^{1/2}
       = \SI{2167.56}{\metre\per\second},
  \label{eq:DCJ}
\end{equation}
is reproduced by the steady integrator as \SI{2167.564}{\metre\per\second}.
The dimensionless activation energy $E=\tilde E/(P_0/\rho_0)$ is the
bifurcation parameter. As in Ref.~\citep{Romick2012}, the pre-exponential
factor $A$ is recalibrated at each $E$ so that the half-reaction length
$\lhalf$ of the steady Zel'dovich--von Neumann--D\"oring (ZND) wave remains
\SI{1}{\micro\metre}; over $E\in[25,32]$ this is achieved to
\SI{0.1}{\percent}. The von Neumann and Chapman--Jouguet states are then
independent of $E$.

\subsection{Reference solution}
\label{sec:reference}

The inviscid bifurcation points of Henrick \emph{et al.} \citep{Henrick2006},
as tabulated by Ref.~\citep{Romick2012}, are reproduced in \cref{tab:reference},
together with the interval ratios $\delta_n=(E_n-E_{n-1})/(E_{n+1}-E_n)$. The
accumulation point is not tabulated in either source; the value
$E_\infty=27.834$ quoted below is obtained from their $E_3$ and $E_4$ by the
geometric extrapolation
\begin{equation}
  E_\infty \approx E_4 + \frac{E_4-E_3}{\delta_\infty-1}, \qquad
  \delta_\infty = 4.669201,
  \label{eq:Einf}
\end{equation}
and the same formula is applied to the present results.

\begin{table}[H]
\centering
\caption{Reference bifurcation points of the inviscid one-step model
\citep{Henrick2006,Romick2012} and interval ratios.}
\label{tab:reference}
\begin{tabular}{@{}cccccccc@{}}
\toprule
$E_0$ & $E_1$ & $E_2$ & $E_3$ & $E_4$ & $\delta_1$ & $\delta_2$ & $\delta_3$ \\
\midrule
25.2650 & 27.1875 & 27.6850 & 27.8017 & 27.82675 & 3.86 & 4.26 & 4.66 \\
\bottomrule
\end{tabular}
\end{table}

\subsection{Resolution metric}
\label{sec:metric}

$\nhalf$ denotes the number of finite-volume cells across the half-reaction
length of the steady ZND wave, which is held fixed by the recalibration of
$A$. This is the quantity tabulated by Refs.~\citep{Henrick2006} and
\citep{Romick2012}, and the same length, so that a cell of the present
calculations and a point of the reference calculations span the same physical
distance at the same $E$. The comparison is one of spacing, not of
information per point: the reference points are collocation points of a
fifth-order scheme, and in a fitted calculation none of them is consumed by
the shock.

\subsection{Computational protocol and diagnostics}
\label{sec:protocol}

The computational domain is $0\le x\le L$ with $L=100\,\lhalf=\SI{100}{\micro\metre}$,
discretised uniformly with $\Delta x=\lhalf/\nhalf$, i.e.\ 400, 800 and 1600
cells for $\nhalf=4$, 8 and 16. The steady ZND solution, obtained by
integrating the reaction-zone equations in the shock-attached frame with the
recalibrated $A$, is mapped to the laboratory frame
($u_{\mathrm{lab}}=u_{\text{shock-frame}}+\DCJ$) and placed with the shock at
$x=0.8L$; ahead of the shock the gas is at rest in the unburnt state
($\rho_0$, $P_0$, $T_0$, $\lambda=0$). Both boundaries are zero-gradient
outflows. The wave propagates in the $+x$ direction and is kept within the
domain by recycling: whenever the leading shock, identified as the right-most
cell with $p>2P_0$, comes within four cells of the downstream boundary, the
entire solution is shifted upstream by $L/4$ and the vacated downstream
quarter is refilled with the unburnt state. Since the gas ahead of the shock
is at rest in the unburnt state, the refilled quarter replaces an identical
state and the shift alters nothing ahead of the wave; it discards $25\,\lhalf$
of burnt products at the upstream end. A recycling event occurs every
$25\,\lhalf$ of travel, i.e.\ every $\approx3.7\,\tc$; that it leaves no
trace in the recorded maxima is verified in Appendix~\ref{app:checks}. 

Each calculation is integrated for 3183 characteristic times
$\tc=\lhalf/\sqrt{RT_0}=\SI{3.14}{\nano\second}$, i.e.\ \SI{10}{\micro\second},
matching Ref.~\citep{Romick2012}, at $\mathrm{CFL}=0.4$; a run at $\nhalf=8$
comprises approximately $5.4\times10^{5}$ time steps. The reaction source is
integrated within each step by an explicit fourth-order Runge--Kutta
sub-integrator with adaptive sub-stepping; its temperature limits are set
above the highest temperature reached ($\approx\SI{6000}{\kelvin}$) so that no
cell's chemistry is ever clamped. The diagnostic is the instantaneous maximum
pressure over the domain, recorded every ten time steps (17 samples per $\tc$
at $\nhalf=8$, 34 at $\nhalf=16$); it is the von Neumann pressure of the
leading shock, and its relative maxima over the final quarter of the
integration ($t\ge\SI{7.5}{\micro\second}$) constitute the bifurcation data,
as in Ref.~\citep{Romick2012}. Before the maxima are extracted a seven-sample
median filter is applied and a maximum is retained only if it exceeds the
adjacent minima by $0.02\,\pN$, where $\pN$ is the steady von Neumann
pressure. Both measures remove the cell-crossing oscillation of Quirk
\citep{Quirk1994}, whose period $\Delta x/D$ is of order $0.04\,\tc$ at
$\nhalf=8$ against a pulsation period of approximately $12\,\tc$
(Appendix~\ref{app:checks} gives the sensitivity to the filter width).

The stability boundary $E_0$ is determined by a single procedure throughout.
Near a supercritical Hopf bifurcation the limit-cycle amplitude satisfies
$A\propto(E-E_0)^{1/2}$, so the first activation energy at which $A$ exceeds a
fixed threshold over-estimates $E_0$. Instead, with the amplitude defined as
the mean of the retained maxima less the median pressure, normalised by $\pN$,
the noise floor is taken as the median amplitude over $E\le25.1$ (where the
steady wave is linearly stable for every scheme considered
\citep{LeeStewart1990}), $A^2$ is fitted linearly against $E$ over the first
$0.5$ in $E$ above the first point whose floor-corrected amplitude exceeds
$0.02$, and $E_0$ is the zero of the fit. The window has the same width at
every sweep spacing (six points at $\Delta E=0.1$, twenty-six at
$\Delta E=0.02$); the quality of the fits and the sensitivity of $E_0$ to the
window and to the sweep spacing are reported in Appendix~\ref{app:checks}.

The period of the pulsation is assigned by the self-similarity of the sequence
of maxima $\{s_n\}$: with
\begin{equation}
  r(q)=\frac{\operatorname{mean}_n|s_{n+q}-s_n|}{\max s-\min s},
  \label{eq:selfsim}
\end{equation}
the period is the smallest $q$ for which $r(q)<0.03$. A count of distinct
maxima, obtained by clustering values whose successive sorted gaps fall below
$0.02\,\pN$, and return maps of $s_{n+1}$ against $s_n$ are reported
alongside. The count is used only up to period-4, since beyond it the spacing
between adjacent levels falls below the clustering threshold
(\cref{sec:bif8}).

\section{Numerical method}
\label{sec:method}

\subsection{Finite-volume discretisation}
\label{sec:fv}

The scheme is a conservative cell-centred finite-volume method with MUSCL
reconstruction and the van Albada limiter, Green--Gauss gradients, a single
forward-Euler update of the conserved variables per time step (there is no
multistage or predictor--corrector time integration, so the scheme is second
order in space and first order in time), and an operator-split reaction
source integrated within each step by an explicit fourth-order Runge--Kutta
sub-integrator with adaptive sub-stepping. The CFL number is
$0.4$ for the reacting and $0.3$ for the inert calculations. The inviscid flux
and the sensor are template parameters of the solver; all other components
are identical in every calculation reported.

\subsection{Lattice Boltzmann flux solver}
\label{sec:lbfs}

At each face the left and right reconstructed primitive states are used to
evaluate the one-dimensional non-free-parameter D1Q4 equilibrium of
Ref.~\citep{YangShuWu2016}, from which two fluxes are formed. The equilibrium
flux $\FI$ is the Euler flux of a single interface state assembled from the
lattice moments with positive lattice velocities taken from the left state
and negative from the right; being the flux of one equilibrium distribution,
it introduces no upwind dissipation. The free-streaming flux $\FII$ is
obtained by letting the two half-distributions stream across the face and is
dissipative at the level of a kinetic flux-vector splitting. The flux used is
\begin{equation}
  \bm{F}=(1-\sigma)\,\FI+\sigma\,\FII,\qquad \sigma\in[0,1].
  \label{eq:blend}
\end{equation}
In the established LBFS the coefficient is a graded function of the
pressure and temperature jumps at the face. The form used here as
configuration \cfg{C} is the improved switch of Li \emph{et al.}
\citep{Li2020} (their Eq.~30),
\begin{align}
  \alpha &= \min\!\Big[\tanh\!\Big(dC\,\frac{|p_L-p_R|}{p_L+p_R}\Big),\;
            \tanh\!\Big(dC\,\frac{|T_L-T_R|}{T_L+T_R}\Big)\Big],\qquad
  d=\min\!\big(1,\,\ell_f^2/\ell_{LR}^2\big),\; C=10,
  \label{eq:alpha_graded}\\
  \alpha^{*} &= \max(\alpha_L,\alpha_R),\qquad
  \alpha_L=\max_{\text{faces of the left cell}}\alpha,
  \label{eq:alpha_cellmax}
\end{align}
with $\ell_f$ the face length and $\ell_{LR}$ the distance between the
adjacent cell centres, so that $d=1$ on the uniform meshes used here. The
reacting-flow switch of Yang \emph{et al.} \citep{Yang2019} (their Eq.~43)
combines the two jumps by a maximum instead of a minimum, so that a
temperature jump without a pressure jump also opens it; with the minimum, a
contact discontinuity does not. The cell reduction \cref{eq:alpha_cellmax}
(Ref.~\citep{Yang2019}, Eqs.~40--41) is common to both and sets the support
of the dissipation: the value applied at a face is the largest value on
either adjacent cell, so the dissipated region is at least two cells wide.

\subsection{Face-local non-equilibrium gate}
\label{sec:gate}

The present scheme replaces \cref{eq:alpha_graded,eq:alpha_cellmax} by
\begin{align}
  \Kn &= \max\!\Big(\frac{|p_L-p_R|}{p_L+p_R},\;\frac{|T_L-T_R|}{T_L+T_R}\Big),
  \label{eq:Kn}\\
  \sigma &= H(\Kn-\Knc),\qquad \Knc=0.1,
  \label{eq:gate}
\end{align}
with $H$ the Heaviside function. \Cref{eq:Kn} is a two-state surrogate for the
moment-space non-equilibrium measure of Ref.~\citep{Thyagarajan2023},
$\varepsilon_M=\big[\sum|M_{pq}-M_{pq}^{\mathrm{eq}}|/\sum|M_{pq}^{\mathrm{eq}}|\big]^{1/2}$:
a face across which the pressure or temperature jump is an appreciable
fraction of its mean is a face at which the two reconstructed states are not
close to a common local equilibrium. The threshold $0.1$ is the conventional
crossover to the rarefied regime and was not adjusted. Three properties
distinguish \cref{eq:Kn,eq:gate} from \cref{eq:alpha_graded,eq:alpha_cellmax}.
The indicator is evaluated inside the flux kernel from the two states already
loaded, without a cell loop, neighbourhood maximum or auxiliary array, so the
support of the dissipation is a set of faces; it is binary, so that set is
well defined and can be audited; and it costs three arithmetic operations and
a comparison per face. Because the semi-discrete right-hand side is then
discontinuous in the state, the gate could in principle open and close
repeatedly at a marginal face; whether it does is a property of the computed
solution rather than of the definition, and is settled by the audit of
\cref{sec:audit}.

A prediction follows from \cref{eq:Kn}. Across the reaction zone the pressure
falls from the von Neumann to the Chapman--Jouguet value, from $34.07$ to
$17.54\,P_0$, over $\nhalf$ faces, so the per-face indicator is approximately
\begin{equation}
  \Kn_{\mathrm{rz}}\approx\frac{34.07-17.54}{\nhalf\,(34.07+17.54)}
  \approx\frac{0.32}{\nhalf},
  \label{eq:Knrz}
\end{equation}
i.e.\ $0.04$ at $\nhalf=8$ and $0.08$ at $\nhalf=4$ against $\Knc=0.1$. The gate is therefore expected to remain closed throughout the reaction zone
at $\nhalf=8$ and to approach threshold there at $\nhalf=4$;
\cref{sec:audit} tests this.

\subsection{Configurations}
\label{sec:configs}

Seven configurations, differing only in the inviscid flux and the sensor,
are compared (\cref{tab:configs}). Configuration \cfg{F} replaces $\FI$ in
\cref{eq:blend} by the arithmetic mean of the two physical fluxes and $\FII$
by HLLC,
$\bm{F}=(1-\sigma)\,\tfrac12[\bm{F}(\bm{W}_L)+\bm{F}(\bm{W}_R)]+\sigma\,\bm{F}_{\mathrm{HLLC}}$,
and is the Riemann-solver analogue of the gated kinetic flux. Configuration
\cfg{C} is the established LBFS switch, \cref{eq:alpha_graded,eq:alpha_cellmax};
it differs from \cfg{A} in support, in being graded rather than binary, and in
combining the pressure and temperature jumps by a minimum rather than a
maximum, so the comparison \cfg{A}--\cfg{C} measures the change from the
established switch to the present gate rather than the effect of support
alone. Configuration \cfg{C$^\prime$} evaluates the gate of
\cref{eq:Kn,eq:gate} exactly as \cfg{A} does and then applies the cell
reduction \cref{eq:alpha_cellmax}; the comparison \cfg{A}--\cfg{C$^\prime$}
changes the support of the sensor and nothing else.

\begin{table}[H]
\centering
\caption{Configurations.}
\label{tab:configs}
\small
\begin{tabular}{@{}lp{0.17\textwidth}p{0.47\textwidth}p{0.15\textwidth}@{}}
\toprule
 & Inviscid flux & Sensor & Support of dissipation \\
\midrule
\cfg{A} & kinetic, \cref{eq:blend} & face-local, \cref{eq:Kn,eq:gate} & one face \\
\cfg{B} & HLLC \citep{Toro2009} & none & every face \\
\cfg{C} & kinetic, \cref{eq:blend} & cell pre-pass, \cref{eq:alpha_graded,eq:alpha_cellmax} \citep{Li2020,Yang2019} & two cells \\
\cfg{C$^\prime$} & kinetic, \cref{eq:blend} & \cref{eq:Kn,eq:gate}, reduced over the cell neighbourhood by \cref{eq:alpha_cellmax} & two cells \\
\cfg{D} & kinetic, \cref{eq:blend} & $\sigma\equiv1$ & every face \\
\cfg{E} & kinetic, \cref{eq:blend} & $\sigma\equiv0$ & none \\
\cfg{F} & central/HLLC blend & face-local, \cref{eq:Kn,eq:gate} & one face \\
\bottomrule
\end{tabular}
\end{table}

\subsection{Implementation}
\label{sec:kraft}

All calculations were performed with KRAFT, a three-dimensional,
cell-centred, matrix-free finite-volume framework for reacting compressible
flow developed at Strawhat CFD. The time step is a sequence of face and
cell kernels expressed through the C++ standard parallel algorithms, so that
one source compiles for multicore processors and, through the NVIDIA HPC
compiler, for graphics processors without device-specific code, in the manner
of Ref.~\citep{LattCoreixasBeny2021}. Inviscid flux, sensor, reconstruction,
chemistry coupling and transport model are compile-time policies of a
\emph{recipe}; the configurations of \cref{tab:configs} are instances of one
code path differing in two policies, and the single-variable control
\cfg{C$^\prime$} is a sensor policy differing from that of \cfg{A} only in its
support. The one-dimensional detonation cases run on a mesh one cell wide in
$y$ and $z$; the two-dimensional case of \cref{sec:twod} is one cell wide in
$z$, so that the extension to three dimensions involves the cost and not the
scheme. Octree adaptive refinement with 2:1 balance is part of the framework
but is not used here; its interaction with the gate is the subject of
\cref{sec:outlook}. KRAFT is at present closed-source; an open release is
planned once the framework is production-ready and its test suite complete.
The data and scripts behind every figure of this paper are released now
(\cref{sec:data}).

\section{Verification on inert problems}
\label{sec:verif}

Five inert problems are computed with every configuration of
\cref{tab:configs}: the Sod shock tube, a modal-decay measurement of the
numerical diffusivity, an isolated contact discontinuity, a slowly moving
shock, and two two-dimensional Riemann problems. Unless a subsection states
otherwise, the gas is calorically perfect with $\gamma=1.4$ and
$R=\SI{287}{\joule\per\kilo\gram\per\kelvin}$, the domain is the unit
interval $0\le x\le\SI{1}{\metre}$ with zero-gradient boundaries, the
discretisation is that of \cref{sec:fv} at $\mathrm{CFL}=0.3$, and the
initial time step is set from the CFL condition on the initial state. The Sod
problem and the contact have exact solutions; the other three are
comparisons between schemes on identical code.

\subsection{Sod shock tube}
\label{sec:sod}

The Sod problem is the standard one in SI units,
$(\rho,u,p)=(\SI{1}{\kilo\gram\per\metre\cubed},0,\SI{e5}{\pascal})$ for
$x<0.5$ and $(0.125,0,10^4)$ for $x>0.5$, integrated to
$t=0.2\,L/\sqrt{p_L/\rho_L}=\SI{6.325e-4}{\second}$ on five meshes of 100 to
1600 cells; the exact solution is obtained by Newton iteration on the
star-region pressure \citep{Toro2009} and the error is the $L^1$ norm of the
density.

The gated kinetic flux is within \SI{7}{\percent} of HLLC in error and
converges at the same rate; the gate recovers about two-thirds of the
accuracy lost by the un-gated kinetic flux; the central/HLLC blend does not
converge.

\begin{figure}[H]
\centering
\includegraphics[width=\textwidth]{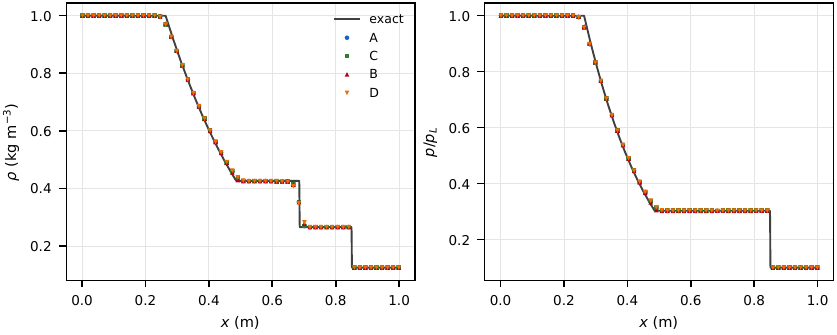}
\caption{Sod problem at $t=0.2$, 400 cells: density (left) and pressure
(right) against the exact solution, configurations \cfg{A}, \cfg{B}, \cfg{C}
and \cfg{D}.}
\label{fig:sod}
\end{figure}

\begin{figure}[H]
\centering
\includegraphics[width=0.55\textwidth]{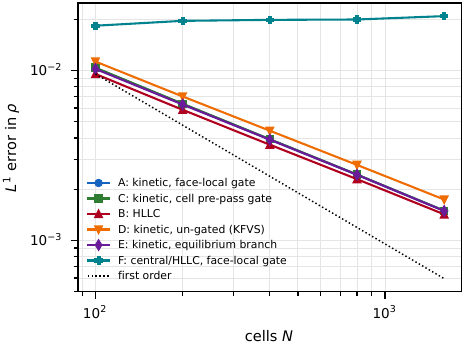}
\caption{$L^1$ density error on the Sod problem against mesh size.
Configurations \cfg{A}--\cfg{E} converge at order $0.67$--$0.70$; \cfg{F}
does not converge.}
\label{fig:sodconv}
\end{figure}

\Cref{tab:sod} and \cref{fig:sod,fig:sodconv} give the errors and the fitted
orders. Configurations \cfg{A}--\cfg{E} converge at $0.67$--$0.70$; the rate
is limited by the contact discontinuity, which converges at order one half
for a monotone scheme \citep{Harten1983}, and is a property of the problem
rather than of the flux. \cfg{A} is \SI{7}{\percent} less accurate than HLLC
at $N=400$ and \SI{5}{\percent} less at $N=1600$; the un-gated kinetic flux
(\cfg{D}) is \SI{21}{\percent} less accurate than HLLC. Configuration \cfg{F}
has an error of $2\times10^{-2}$ on every mesh.

\begin{table}[H]
\centering
\caption{Sod problem: $L^1$ error in density and fitted order of convergence.}
\label{tab:sod}
\begin{tabular}{@{}ccccccc@{}}
\toprule
Configuration & $N=100$ & $N=200$ & $N=400$ & $N=800$ & $N=1600$ & order \\
\midrule
\cfg{A} & 1.032e-2 & 6.335e-3 & 3.924e-3 & 2.434e-3 & 1.493e-3 & 0.70 \\
\cfg{B} & 9.525e-3 & 5.861e-3 & 3.653e-3 & 2.291e-3 & 1.422e-3 & 0.68 \\
\cfg{C} & 1.037e-2 & 6.367e-3 & 3.937e-3 & 2.440e-3 & 1.494e-3 & 0.70 \\
\cfg{D} & 1.127e-2 & 7.025e-3 & 4.415e-3 & 2.778e-3 & 1.738e-3 & 0.67 \\
\cfg{E} & 1.020e-2 & 6.299e-3 & 3.912e-3 & 2.430e-3 & 1.489e-3 & 0.69 \\
\cfg{F} & 1.831e-2 & 1.956e-2 & 1.982e-2 & 1.992e-2 & 2.085e-2 & $-0.04$ \\
\bottomrule
\end{tabular}
\end{table}

\subsection{Numerical diffusivity}
\label{sec:nu}

The effective numerical diffusivity of each flux in smooth flow, where the
gate does not open, is measured by modal decay on a periodic domain of 128
cells with $\Delta x=\SI{1.25e-7}{\metre}$, in the thermodynamic state of
\cref{sec:model} with the reaction switched off ($A=0$), at
$\mathrm{CFL}=0.4$. A uniform base flow
$(\rho_0,u_0,p_0)=(\SI{1}{\kilo\gram\per\metre\cubed},\SI{1000}{\metre\per\second},\SI{101325}{\pascal})$
carries a single Fourier mode of wavenumber $k=2\pi m/(128\,\Delta x)$,
$m=2,\dots,64$, of relative amplitude $\varepsilon=10^{-3}$ (entropy mode:
$\rho'=\varepsilon\rho_0\sin kx$ at constant $p$ and $u$) or $10^{-4}$
(acoustic mode: the right-running simple-wave invariant
$u'=\varepsilon c_0\sin kx$, $\rho'=\rho_0u'/c_0$, $p'=\rho_0c_0u'$). The
modal amplitude $A(t)=|\langle f',e^{-ikx}\rangle|$ is recorded at every
step, $\ln A$ is fitted linearly in $t$ over $0.08<A/A(0)<0.85$, and
$\nu_{\mathrm{num}}=-(\mathrm{d}\ln A/\mathrm{d}t)/k^2$; the measurement is
in the linear regime (Appendix~\ref{app:checks}).

\begin{figure}[H]
\centering
\includegraphics[width=0.55\textwidth]{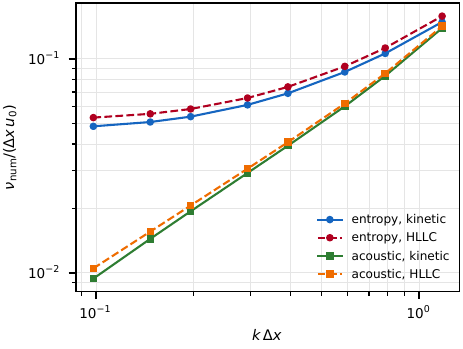}
\caption{Numerical diffusivity $\nu_{\mathrm{num}}(k)$ of entropy and
acoustic modes for the kinetic flux and HLLC at identical reconstruction.}
\label{fig:nuk}
\end{figure}

The kinetic flux is less dissipative than HLLC at every wavenumber and in
both mode families, by \SI{10}{\percent} at $k\Delta x\approx0.1$ and by
\SIrange{2}{6}{\percent} at $k\Delta x\approx1$, where the limiter rather than
the flux sets the dissipation (\cref{tab:nu}, \cref{fig:nuk}).

\begin{table}[H]
\centering
\caption{Numerical diffusivity $\nu_{\mathrm{num}}/(\Delta x\,u_0)$, kinetic
flux and HLLC at identical reconstruction, limiter and CFL.}
\label{tab:nu}
\begin{tabular}{@{}ccccccc@{}}
\toprule
$k\Delta x$ & acoustic, kinetic & acoustic, HLLC & ratio & entropy, kinetic & entropy, HLLC & ratio \\
\midrule
0.098 & 0.00938 & 0.01048 & 0.896 & 0.04837 & 0.05313 & 0.910 \\
0.196 & 0.01938 & 0.02061 & 0.940 & 0.05367 & 0.05829 & 0.921 \\
0.393 & 0.03925 & 0.04077 & 0.963 & 0.06898 & 0.07395 & 0.933 \\
0.785 & 0.08326 & 0.08549 & 0.974 & 0.10600 & 0.11242 & 0.943 \\
1.178 & 0.13921 & 0.14209 & 0.980 & 0.14867 & 0.15843 & 0.938 \\
\bottomrule
\end{tabular}
\end{table}

\subsection{Isolated contact discontinuity}
\label{sec:contact}

A density jump of $8:1$ at uniform pressure and velocity,
$(\rho,u,p)=(1,\SI{100}{\metre\per\second},\SI{e5}{\pascal})$ for $x<0.25$
and $(0.125,100,10^5)$ for $x>0.25$, is advected over \SI{0.25}{\metre} on
400 cells ($t=\SI{2.5e-3}{\second}$). The temperature jumps by the same
factor, so $\Kn_T=7/9$ and the gate opens at the one or two faces straddling
the jump and nowhere else. The numerical thickness is the number of cells in
which the density lies strictly between \SI{5}{\percent} and
\SI{95}{\percent} of the jump.

The equilibrium branch alone resolves the contact in 15 cells and HLLC in
22; the gated kinetic schemes recover the thickness of the equilibrium
branch (16 and 15 cells), the un-gated kinetic flux spreads it over 40, and
the central/HLLC blend is odd--even unstable.

\begin{figure}[H]
\centering
\includegraphics[width=0.55\textwidth]{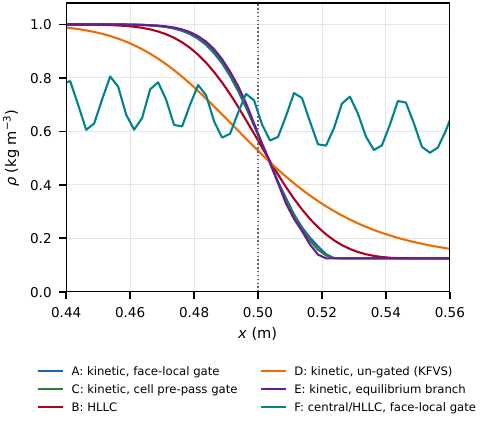}
\caption{Isolated contact discontinuity after advection over a quarter of the
domain, 400 cells. The central/HLLC blend (\cfg{F}) is odd--even unstable over
the uniform-pressure region, where its gate is closed.}
\label{fig:contact}
\end{figure}

\Cref{tab:contact} and \cref{fig:contact} give the thicknesses. The un-gated
kinetic flux (\cfg{D}) spreads the profile because its dissipative branch is
applied across the numerically spread wings as well as at the jump; the
central/HLLC blend (\cfg{F}), with its gate closed over the uniform-pressure
wings, supports an odd--even mode that grows to a density overshoot of
\SI{28}{\percent} of the jump and spreads the profile over 184 cells.

\begin{table}[H]
\centering
\caption{Isolated contact: numerical thickness after advection over $0.25$ of
the domain, 400 cells. \textsuperscript{a}\,For \cfg{F} the last column is the
amplitude of the odd--even mode over the uniform-pressure region
(\cref{fig:contact}), not an overshoot at the contact as in the other rows.}
\label{tab:contact}
\begin{tabular}{@{}ccc@{}}
\toprule
Configuration & thickness (cells) & overshoot in $\rho/\Delta\rho$ \\
\midrule
\cfg{E} & 15  & 3.3e-4 \\
\cfg{C} & 15  & 2.5e-4 \\
\cfg{A} & 16  & 3.1e-4 \\
\cfg{B} & 22  & 4.9e-5 \\
\cfg{D} & 40  & 2.7e-4 \\
\cfg{F} & 184 & 2.9e-1\textsuperscript{a} \\
\bottomrule
\end{tabular}
\end{table}

\subsection{Slowly moving shock}
\label{sec:slowshock}

The cell-crossing noise of Quirk \citep{Quirk1994}, one of the two error
mechanisms acting on the stability boundary (\cref{sec:intro}), is measured
on a Mach-3 shock whose laboratory-frame speed is $0.05\,a_0$, so that it
crosses one cell in approximately eight time steps. The upstream state
$(\rho,u,p)=(1\,\mathrm{kg/m^3}, D+3a_0, 10^5\,\mathrm{Pa})$ occupies
$x<0.5$ and the Rankine--Hugoniot downstream state
$(3.857, D+3a_0/3.857, 10.333\times10^5)$ occupies $x>0.5$, with
$D=0.05\,a_0$ and $a_0=\sqrt{\gamma p/\rho}$ upstream; the upstream state
enters at $x=0$ supersonically and is prescribed there, the downstream
boundary is a zero-gradient outflow, and the calculation runs on 400 cells
until the shock has crossed 20 cells. The post-shock pressure is examined
over a window from 15 cells behind the shock to 15 cells from the outflow:
its r.m.s.\ and maximum deviation from uniformity, and the mean second
difference, which isolates the grid-scale content.

Every stable configuration reproduces the Rankine--Hugoniot ratio to
\SI{0.6}{\percent} and places the shock within one cell of its exact
position. The gated kinetic flux leaves $1.4$ times the post-shock r.m.s.\ of
HLLC, with grid-scale content larger by \SI{6}{\percent}; the three gated
kinetic configurations are indistinguishable, so the excess is a property of
the kinetic branches and not of the sensor.

\begin{table}[H]
\centering
\caption{Slowly moving shock (Mach 3, speed $0.05\,a_0$, 400 cells, shock
displaced 20 cells): pressure ratio across the shock against the
Rankine--Hugoniot value 10.333, and post-shock pressure non-uniformity.}
\label{tab:slowshock}
\begin{tabular}{@{}lcccc@{}}
\toprule
Configuration & $p_{\mathrm{post}}/p_{\mathrm{pre}}$ & $p'_{\mathrm{rms}}/\bar p$ & max.\ deviation & mean $|\partial^2 p|/\bar p$ \\
\midrule
\cfg{A} & 10.363 & 3.56e-3 & 8.28e-3 & 1.26e-4 \\
\cfg{C$^\prime$} & 10.364 & 3.58e-3 & 8.28e-3 & 1.21e-4 \\
\cfg{C} & 10.363 & 3.58e-3 & 8.27e-3 & 1.23e-4 \\
\cfg{B} & 10.355 & 2.55e-3 & 7.16e-3 & 1.19e-4 \\
\cfg{D} & 10.359 & 3.33e-3 & 7.95e-3 & 1.20e-4 \\
\cfg{E} & 10.301 & 2.56e-3 & 5.42e-3 & 7.69e-5 \\
\cfg{F} & 13.438 & 1.22e-1 & 2.00e-1 & 1.48e-1 \\
\bottomrule
\end{tabular}
\end{table}

\Cref{tab:slowshock} gives the figures. The un-gated dissipative branch
(\cfg{D}) is marginally quieter than the gated scheme, and the equilibrium
branch alone (\cfg{E}) is the quietest configuration, with the r.m.s.\ of
HLLC and \SI{35}{\percent} less grid-scale content; \cfg{F} is odd--even
unstable here as on the contact. The direction of the difference between
\cfg{A} and \cfg{B} is that of the downward displacement of the stability
boundary in \cref{sec:E0refine,sec:attribution}; the test does not quantify
that displacement.

\subsection{Two-dimensional Riemann problems}
\label{sec:riemann2d}

The resolution of slip lines and their roll-up, and the behaviour of oblique
and interacting shocks on a Cartesian grid, are exercised by two of the
two-dimensional Riemann problems of Lax \& Liu \citep{LaxLiu1998}, in which
the unit square is divided into four quadrants of constant state; the
solutions have no closed form but are well characterised
\citep{LaxLiu1998,KurganovTadmor2002}. Both are computed with every scheme
of \cref{tab:configs} on $400\times400$ cells with zero-gradient boundaries,
in SI units by the same scaling as the Sod problem (pressure by $10^5$,
velocity by $\sqrt{10^5}$, density unchanged). Configuration~3 (four shocks;
non-dimensional states $(\rho,u,v,p)$ of $(1.5,0,0,1.5)$,
$(0.5323,1.206,0,0.3)$, $(0.138,1.206,1.206,0.029)$ and
$(0.5323,0,1.206,0.3)$ in the NE, NW, SW and SE quadrants, $t=0.3$) produces
a jet along the diagonal whose head rolls up; configuration~12 (two shocks
and two contacts; $(0.5313,0,0,0.4)$, $(1,0.7276,0,1)$, $(0.8,0,0,1)$ and
$(1,0,0.7276,1)$, $t=0.25$) produces two slip lines that roll up into a
spiral. The measures are the width of the vertical contact of
configuration~12 at $y=0.40$ and of the vertical shock of configuration~3 at
$y=0.10$ (cells between 10 and \SI{90}{\percent} of the jump), and the total
variation of density along the main diagonal.

The two-dimensional problems reproduce the one-dimensional decomposition:
the gated kinetic schemes and the equilibrium branch resolve the slip-line
roll-up of configuration~12 in six cells against seven for HLLC and eight
for the established switch; the un-gated kinetic flux spreads it over
fifteen and loses the roll-up; the face-local gate and its cell-supported
counterpart are indistinguishable, as in every inert test.

\begin{figure}[H]
\centering
\begin{subfigure}[t]{\textwidth}\centering
  \includegraphics[width=\textwidth]{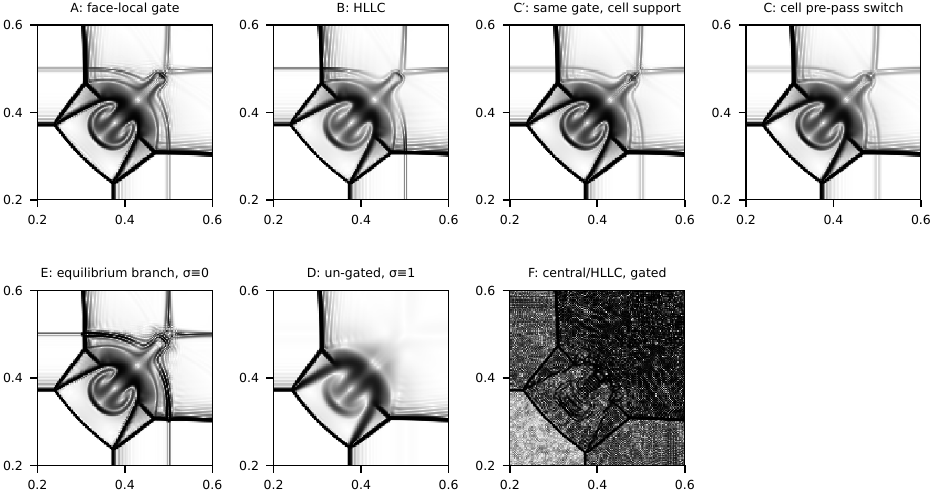}
  \caption{Configuration 3 (four shocks), $t=0.3$, $[0.2,0.6]^2$.}
\end{subfigure}\\[4pt]
\begin{subfigure}[t]{\textwidth}\centering
  \includegraphics[width=\textwidth]{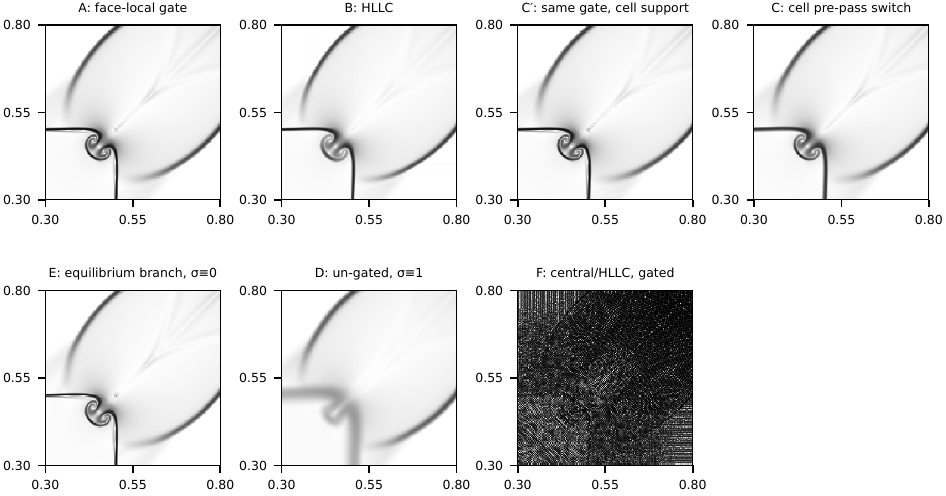}
  \caption{Configuration 12 (two shocks, two contacts), $t=0.25$, $[0.3,0.8]^2$.}
\end{subfigure}
\caption{Two-dimensional Riemann problems on $400\times400$ cells: numerical
schlieren $\exp(-15\,|\nabla\rho|/\max|\nabla\rho|)$ of the interaction
region for the seven configurations of \cref{tab:configs}.}
\label{fig:r2d}
\end{figure}

\begin{table}[H]
\centering
\caption{Two-dimensional Riemann problems: width (cells between 10 and
\SI{90}{\percent} of the jump) of the vertical contact of configuration~12 at
$y=0.40$ and of the vertical shock of configuration~3 at $y=0.10$, and the
total variation of density along the main diagonal, which crosses the
interaction region. \cfg{F} is odd--even unstable in both configurations and
its entries are not meaningful.}
\label{tab:r2d}
\begin{tabular}{@{}lcccc@{}}
\toprule
 & \multicolumn{2}{c}{configuration 12} & \multicolumn{2}{c}{configuration 3} \\
\cmidrule(lr){2-3}\cmidrule(lr){4-5}
Configuration & contact width & TV$(\rho)$ & shock width & TV$(\rho)$ \\
\midrule
\cfg{A} & 6 & 2.19 & 2 & 2.52 \\
\cfg{C$^\prime$} & 6 & 2.22 & 2 & 2.52 \\
\cfg{C} & 8 & 2.09 & 2 & 2.38 \\
\cfg{B} & 7 & 2.09 & 1 & 2.36 \\
\cfg{D} & 15 & 1.97 & 2 & 1.84 \\
\cfg{E} & 6 & 2.22 & 2 & 2.62 \\
\cfg{F} & (7) & (40.9) & (2) & (35.9) \\
\bottomrule
\end{tabular}
\end{table}

\Cref{fig:r2d} and \cref{tab:r2d} give the fields and the measures. In
configuration~3 the rolled-up head of the diagonal jet is resolved by
\cfg{A}, \cfg{C$^\prime$} and \cfg{C} and is somewhat more diffuse in HLLC;
the equilibrium branch alone gives the sharpest structure but carries
visible oscillations along the slip lines and behind the shocks, which the
gate removes. Shocks are captured within one or two cells by every stable
configuration. Neither problem contains a strong grid-aligned shock of the
kind that triggers the carbuncle instability, which these calculations
therefore do not test (\cref{sec:outlook}).

\section{One-dimensional detonation dynamics}
\label{sec:results}

\subsection{The gate opens only at the leading shock}
\label{sec:audit}

Two measurements locate the dissipation. Since \cref{eq:Kn} depends only on
the face states, the indicator was evaluated on the converged solution at
$E=28.0$ at every interior face for $\nhalf=4$, 8 and 16, using cell-centre
jumps, which bound the reconstructed face jumps from above wherever the
solution is smooth; and the number of gated faces was recorded at every
sample of a full $3183\,\tc$ integration at $E=28$ for $\nhalf=4$ and 8.

The gate opens at three or four faces, all at the leading shock, at every
resolution, and at no face in the reaction zone; over a full integration the
count never leaves the range three to five. The prediction of
\cref{eq:Knrz} holds: the reaction-zone indicator is $0.059$ at $\nhalf=8$
and $0.076$ at $\nhalf=4$ against the estimates $0.04$ and $0.08$, so the
margin to threshold is a factor of two at $\nhalf=8$ and \SI{25}{\percent}
or less at $\nhalf=4$.

\begin{figure}[H]
\centering
\includegraphics[width=0.6\textwidth]{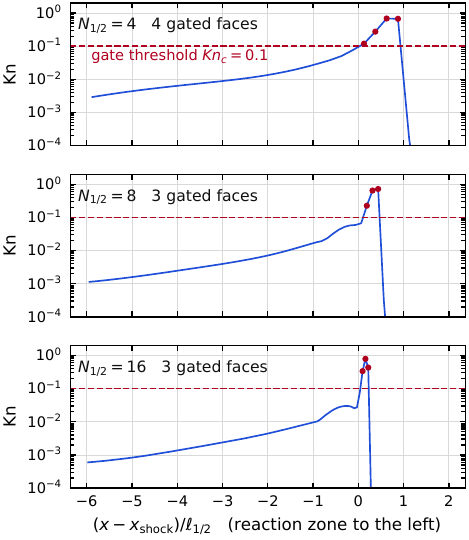}
\caption{Non-equilibrium indicator $\Kn$ through the detonation at $E=28.0$
for $\nhalf=4$, 8 and 16; dashed line, $\Knc=0.1$; filled symbols, gated
faces. Abscissa in half-reaction lengths from the leading shock; the reaction
zone lies to the left.}
\label{fig:sigma}
\end{figure}

\Cref{fig:sigma} and \cref{tab:audit} give the snapshot audit. Since the
number of gated faces is fixed while the cells shrink, the extent of the
artificially dissipated region decreases in proportion to $\Delta x$; the
reaction-zone values in \cref{tab:audit} are upper bounds on those seen by
the gate and the margins to threshold are lower bounds.

\begin{table}[H]
\centering
\caption{Sensor activity through the detonation at $E=28.0$.}
\label{tab:audit}
\small
\begin{tabular}{@{}ccccc@{}}
\toprule
$\nhalf$ & \shortstack{faces gated\\/ total} & \shortstack{gated faces in\\reaction zone} & \shortstack{max $\Kn$ in\\reaction zone} & \shortstack{extent of\\gated region} \\
\midrule
4  & 4 / 399  & 0 of 12 & 0.0758 & $1.00\,\lhalf$ \\
8  & 3 / 799  & 0 of 24 & 0.0590 & $0.38\,\lhalf$ \\
16 & 3 / 1599 & 0 of 47 & 0.0299 & $0.19\,\lhalf$ \\
\bottomrule
\end{tabular}
\end{table}

\begin{figure}[H]
\centering
\includegraphics[width=0.75\textwidth]{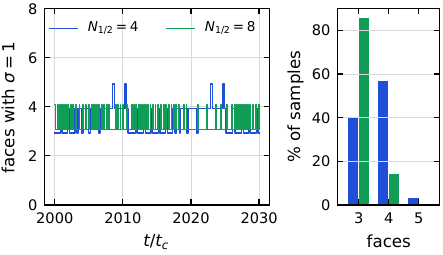}
\caption{Number of interior faces with $\sigma=1$ at every sample of the
$E=28$ integration to $3183\,\tc$ (configuration \cfg{A}). Left, a
$30\,\tc$ window, about three pulsations; right, the distribution over the
whole integration.}
\label{fig:gate_history}
\end{figure}

The gated faces at $\nhalf=8$ and 16 carry $\Kn$ between $0.3$ and $0.9$,
far above threshold; the only near-threshold faces occur at $\nhalf=4$. The
time record (\cref{fig:gate_history}) shows no chatter: at $\nhalf=8$ the
gate holds three faces for \SI{86}{\percent} of the samples and four for the
remainder, and at $\nhalf=4$ three or four faces with five in
\SI{3}{\percent}. The fourth face appears where the lead shock crosses a cell
boundary, so the gate is open on the shock and only there, with no
intermittent opening in the reaction zone.

\subsection{The bifurcation sequence is reproduced at $\nhalf=8$, displaced upward beyond the first doubling}
\label{sec:bif8}

351 solutions were computed for $E\in[25,32]$ at $\Delta E=0.02$ with
$\nhalf=8$ (configuration \cfg{A}), and the thresholds were assigned by the
criteria of \cref{sec:protocol}. Four of them---one in each regime of the
cascade---were repeated to $10\,000\,\tc$, three times the integration of the
sweep, to confirm that the orbits are not slowly decaying transients.

Every bifurcation of the reference sequence is present, in order
(\cref{tab:thresholds}); the waveforms of the whole route to chaos, including
the period-3 window and its own doubling, are collected in
\cref{fig:dyn_series}. The stability boundary is recovered to $0.13$
(\SI{0.5}{\percent}) and the first period doubling to $0.11$; the
thresholds beyond $E_1$ are displaced upward by a nearly constant
$0.22$--$0.28$, so that the spacing of the bifurcations is reproduced more
accurately than their location. The interval ratios $3.58$, $3.75$ and $4.0$
increase toward Feigenbaum's constant, and the extrapolated accumulation
point, $28.11$, agrees with the activation energy at which periodicity is
lost, $28.12$.

\begin{table}[H]
\centering
\caption{Bifurcation points at $\nhalf=8$ against the reference. $E_\infty$ is
obtained from $E_3$ and $E_4$ by the extrapolation of \cref{sec:reference}.
\textsuperscript{a}\,$E_4$ rests on the marginal period-16 assignment at
$E=28.10$ (\cref{tab:selfsim}); see the text for the resulting range of
$\delta_3$.}
\label{tab:thresholds}
\small
\begin{tabular}{@{}lccccccccc@{}}
\toprule
 & $E_0$ & $E_1$ & $E_2$ & $E_3$ & $E_4$ & $E_\infty$ & $\delta_1$ & $\delta_2$ & $\delta_3$ \\
\midrule
Reference \citep{Henrick2006} & 25.2650 & 27.1875 & 27.6850 & 27.8017 & 27.82675 & 27.834 & 3.86 & 4.26 & 4.66 \\
Present, $\nhalf=8$           & 25.14   & 27.30   & 27.90   & 28.06   & $28.10\pm0.02$ & 28.11  & 3.58 & 3.75 & 4.0\textsuperscript{a} \\
Difference                    & $-0.13$ & $+0.11$ & $+0.22$ & $+0.26$ & $+0.27$  & $+0.28$ & & & \\
\bottomrule
\end{tabular}
\end{table}

\begin{figure}[H]
\centering
\includegraphics[width=0.68\textwidth]{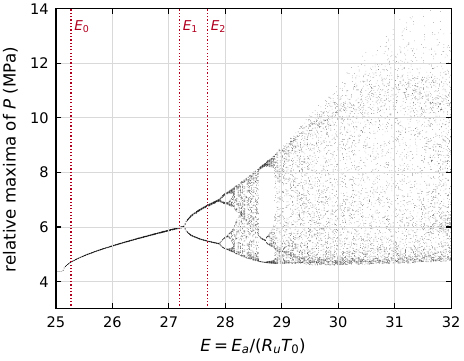}
\caption{Relative maxima of the leading-shock pressure against activation
energy, configuration \cfg{A}, $\nhalf=8$. Dotted lines: $E_0$, $E_1$, $E_2$
of Henrick \emph{et al.} \citep{Henrick2006}.}
\label{fig:bif8}
\end{figure}

\begin{figure}[H]
\centering
\begin{subfigure}[b]{0.46\textwidth}
  \centering
  \includegraphics[width=\textwidth]{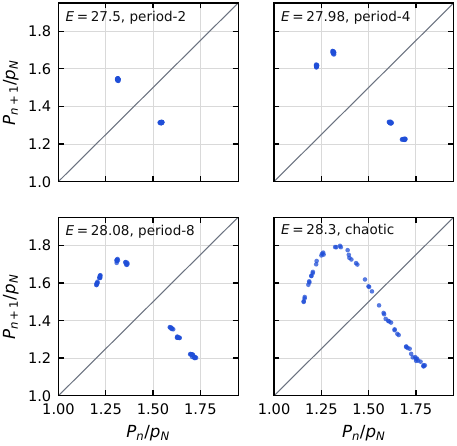}
  \caption{}
  \label{fig:return}
\end{subfigure}\hfill
\begin{subfigure}[b]{0.52\textwidth}
  \centering
  \includegraphics[width=\textwidth]{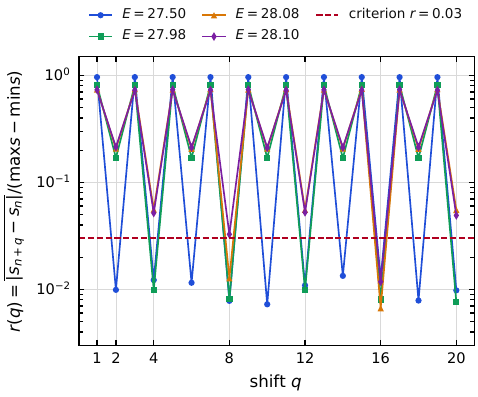}
  \caption{}
  \label{fig:selfsim}
\end{subfigure}
\caption{Period identification at $\nhalf=8$. (\subref{fig:return}) Return
maps of successive maxima at $E=27.50$, 27.98, 28.08 and 28.30.
(\subref{fig:selfsim}) Self-similarity residual $r(q)$ against shift $q$;
dashed line, the criterion $r<0.03$.}
\label{fig:period}
\end{figure}

\Cref{fig:bif8} shows the bifurcation diagram and \cref{fig:period} and
\cref{tab:selfsim} the period assignments. The two criteria agree through
period-4. Beyond it the count of distinct maxima saturates at five or six,
because adjacent levels of the period-8 and period-16 orbits are separated by
less than the $0.02\,\pN$ clustering threshold; the return maps
(\cref{fig:return}) show the eight fixed points at $E=28.08$ directly.
Period-16 at $E=28.10$ is assigned at the stated criterion, with
$r(8)=0.033$ marginally above it, so $E_4$ is quoted as $28.10\pm0.02$ and
$\delta_3=(E_3-E_2)/(E_4-E_3)$, which depends on the $0.04$ interval
$E_4-E_3$, carries the corresponding uncertainty ($\delta_3$ between 2.7 and
8 for $E_4$ between 28.12 and 28.08); the first two ratios do not depend on
$E_4$. At $E=28.30$ no shift satisfies the criterion and the return map
collapses onto a smooth unimodal curve.

\begin{table}[H]
\centering
\caption{Self-similarity residual $r(q)$ of the sequence of maxima at
$\nhalf=8$, the assigned period $q^{*}$ (smallest $q$ with $r(q)<0.03$), and
the number of distinct maxima at the $0.02\,\pN$ clustering threshold.}
\label{tab:selfsim}
\begin{tabular}{@{}ccccccc@{}}
\toprule
$E$ & $r(2)$ & $r(4)$ & $r(8)$ & $r(16)$ & $q^{*}$ & distinct maxima \\
\midrule
27.50 & 0.010 & 0.012 & 0.008 & 0.013 & 2  & 2 \\
27.98 & 0.170 & 0.010 & 0.008 & 0.008 & 4  & 4 \\
28.08 & 0.207 & 0.056 & 0.013 & 0.007 & 8  & 5 \\
28.10 & 0.214 & 0.052 & 0.033 & 0.012 & 16 & 6 \\
28.30 & 0.609 & 0.217 & 0.356 & 0.501 & --- & 9 \\
\bottomrule
\end{tabular}
\end{table}

The orbits are time-invariant. In the four calculations carried to
$10\,000\,\tc$ the assigned period is unchanged in every $2000\,\tc$ window
of the record---period-2 at $E=27.50$, period-4 at $27.98$, period-8 at
$28.08$ and aperiodic at $28.30$---and the amplitude of the orbit is constant
to three decimal places, as is the mean wave speed ($D/\DCJ=1.0004$).

Two consequences of the displacement are recorded for later sections. At a
fixed activation energy in the deep cascade the computed period is lower
than the reference (period-2 at $E=27.82$, where shock fitting gives
period-8), which is why \cref{sec:dynamics} compares regimes rather than
activation energies; and the sign of the displacement differs between the
stability boundary, which lies below the reference, and the deeper
thresholds, which lie above it.

\subsection{The stability boundary converges to within $\pm0.1$ and no further}
\label{sec:E0refine}

$E_0$ was determined by the procedure of \cref{sec:protocol} from the
$\Delta E=0.02$ sweeps at $\nhalf=4$, 8 and 16 and from five calculations at
$E=25.2$--$25.6$ ($\Delta E=0.1$) at $\nhalf=32$; in addition, the four
calculations closest to onset at $\nhalf=16$ ($E=25.28$, $25.32$, $25.36$,
$25.40$) were continued to $12\,000\,\tc$, with $\nhalf=8$ at the same $E$
as controls.

\begin{figure}[H]
\centering
\includegraphics[width=0.55\textwidth]{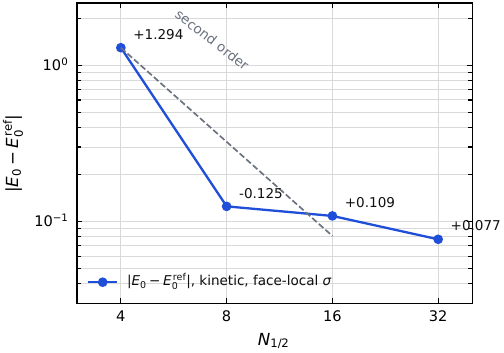}
\caption{Error in the stability boundary of configuration \cfg{A} against
resolution, by the procedure of \cref{sec:protocol}; annotations give the
signed error. Dashed line, second-order reference.}
\label{fig:e0conv}
\end{figure}

The error in $E_0$ is $+1.29$, $-0.13$, $+0.11$ and $+0.08$ at $\nhalf=4$,
8, 16 and 32 (\cref{tab:E0refine}, \cref{fig:e0conv}): it falls by an order
of magnitude between $\nhalf=4$ and 8, changes sign without decreasing in
magnitude between 8 and 16, and falls by a factor $1.4$ between 16 and 32.
The onset is therefore within $0.13$ of the reference at every $\nhalf\ge8$,
and its approach to the reference beyond $\nhalf=8$ is far slower than
second order.

\begin{table}[H]
\centering
\caption{Stability boundary of configuration \cfg{A} under mesh refinement.
\textsuperscript{a}\,At $\nhalf=32$, five calculations at $E=25.2$--$25.6$,
$\Delta E=0.1$; the fit uses the three unstable points and no noise-floor
correction.}
\label{tab:E0refine}
\begin{tabular}{@{}cccc@{}}
\toprule
$\nhalf$ & $E_0$ & $E_0-25.2650$ & $R^2$ of the $A^2$ fit \\
\midrule
4  & 26.559 & $+1.294$ & 0.985 \\
8  & 25.140 & $-0.125$ & 0.997 \\
16 & 25.374 & $+0.109$ & 0.999 \\
32 & 25.342 & $+0.077$ & 0.999\textsuperscript{a} \\
\bottomrule
\end{tabular}
\end{table}

\paragraph{Two candidate error sources.} A sign reversal cannot arise from a
single error source. Two sources with different dependence on resolution
were considered: cell-crossing noise \citep{Quirk1994}, which biases the
onset downward and whose amplitude decreases with refinement (the sawtooth in
the stable branch is \SI{2.4}{\percent} of $\pN$ at $\nhalf=4$ and
\SI{0.9}{\percent} at $\nhalf=8$); and the finite integration time, which
would bias the onset upward independently of resolution, since near a Hopf
point the growth rate vanishes linearly in $E-E_0$ and a mode close to onset
neither distinguishes itself from a stable one nor saturates within a fixed
window.

\paragraph{Test of the finite-time hypothesis.} At $\nhalf=16$ the amplitude
at $E=25.40$ is saturated at $0.039\,\pN$ from $2000\,\tc$ onward and is
unchanged to $12\,000\,\tc$; at $E=25.36$ it decays monotonically from
$0.009$ to $0.002\,\pN$ with a time constant of $3500\,\tc$; at $25.28$ and
$25.32$ it is below $0.001\,\pN$ throughout. The Hopf law with the slope
measured at $\nhalf=8$ places the $\nhalf=16$ onset at $25.375$ from the
saturated point alone, in agreement with the $25.374$ of the $3183\,\tc$
sweep. At $\nhalf=8$ the same four $E$ are all unstable and their saturated
amplitudes change by less than \SI{1}{\percent} between $3183$ and
$12\,000\,\tc$. The upward displacement at $\nhalf=16$ is therefore not a
finite-time effect: $E_0(16)=25.37\pm0.01$ is converged in time.

\paragraph{What remains open.} The downward bias at $\nhalf=8$ is consistent
in direction with the cell-crossing noise measured in \cref{sec:slowshock},
but no mechanism has been identified for the residual $+0.11$ at $\nhalf=16$
and $+0.08$ at 32, and whether that residual is the remaining error of a
slowly converging sequence or a systematic difference between the captured
and the fitted calculation cannot be decided from four resolutions.

\subsection{At marginal resolution the onset is set by the support of the sensor, not by the flux}
\label{sec:attribution}

Configurations \cfg{A}, \cfg{B} and \cfg{C} were run at $\nhalf=4$ and 8 for
$E\in[25,29]$ at $\Delta E=0.1$, and configuration \cfg{C$^\prime$} at
$\nhalf=4$ over the same range; $E_0$ was determined by the procedure of
\cref{sec:protocol} on all data sets.

\begin{figure}[H]
\centering
\begin{subfigure}[b]{0.49\textwidth}
  \centering
  \includegraphics[width=\textwidth]{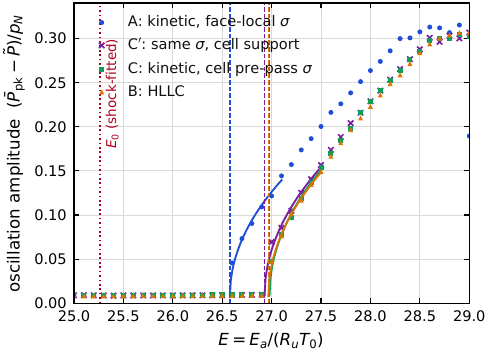}
  \caption{}
  \label{fig:attrib_n4}
\end{subfigure}\hfill
\begin{subfigure}[b]{0.49\textwidth}
  \centering
  \includegraphics[width=\textwidth]{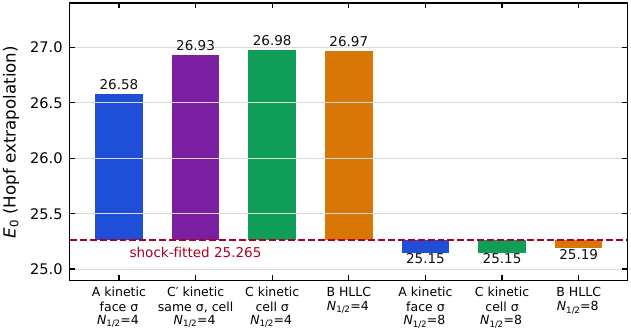}
  \caption{}
  \label{fig:e0ladder}
\end{subfigure}
\caption{Influence of flux and sensor. (\subref{fig:attrib_n4}) Oscillation
amplitude against activation energy at $\nhalf=4$ for configurations \cfg{A},
\cfg{C$^\prime$}, \cfg{C} and \cfg{B}; solid curves, the fitted Hopf law;
dashed verticals, the extrapolated $E_0$; dotted vertical, the reference.
(\subref{fig:e0ladder}) $E_0$ by configuration and resolution,
$\Delta E=0.1$, same procedure.}
\label{fig:attrib}
\end{figure}

At $\nhalf=4$ the face-local gate places the onset $0.40$ below the cell-wide
switch with the flux unchanged (\cfg{A}--\cfg{C}), and $0.35$ below the same
gate with its support widened to the cell neighbourhood
(\cfg{A}--\cfg{C$^\prime$}), whereas replacing the kinetic flux by HLLC with
the dissipation held cell-wide (\cfg{C}--\cfg{B}) moves it by $0.01$
(\cref{tab:ladder}, \cref{fig:attrib}). At $\nhalf=8$ all configurations
agree to $0.04$, the sampling interval of the sweep. The displacement at
marginal resolution is produced by the support of the sensor, not by the form
of its variable and not by the flux.

\begin{table}[H]
\centering
\caption{Stability boundary by configuration and resolution, $\Delta E=0.1$,
procedure of \cref{sec:protocol}.}
\label{tab:ladder}
\begin{tabular}{@{}cccccccc@{}}
\toprule
$\nhalf$ & \cfg{A} & \cfg{C$^\prime$} & \cfg{C} & \cfg{B} & \cfg{A}$-$\cfg{C$^\prime$} & \cfg{A}$-$\cfg{C} & \cfg{C}$-$\cfg{B} \\
\midrule
4 & 26.58 ($+1.31$) & 26.93 ($+1.66$) & 26.98 ($+1.71$) & 26.97 ($+1.70$) & $-0.35$ & $-0.40$ & $+0.01$ \\
8 & 25.15 ($-0.12$) & --- & 25.15 ($-0.12$) & 25.19 ($-0.08$) & --- & $0.00$  & $-0.04$ \\
\bottomrule
\end{tabular}
\end{table}

\paragraph{What each comparison isolates.} \cfg{A}--\cfg{C} holds the flux
fixed and changes the sensor; \cfg{C}--\cfg{B} holds the dissipation
cell-wide and changes the flux. \cfg{C} differs from \cfg{A} in two respects,
the sensor variable (the graded $\alpha$ of \cref{eq:alpha_graded} against
the binary gate of \cref{eq:gate}) and its support; \cfg{C$^\prime$} isolates
the second by evaluating the gate of \cref{eq:Kn,eq:gate} exactly as \cfg{A}
does and then applying the cell reduction \cref{eq:alpha_cellmax}, so that
\cfg{A}--\cfg{C$^\prime$} changes the support alone. \cfg{C$^\prime$} places
the onset at $26.93$, within $0.05$ of \cfg{C} and $0.04$ of \cfg{B}, and
its amplitude curve lies on those of \cfg{B} and \cfg{C} at every $E$
(\cref{fig:attrib_n4}).

\paragraph{Details.} Above onset at $\nhalf=4$, \cfg{A}'s amplitude exceeds
the others at every $E$ and \cfg{A} reaches its first period doubling near
$E=28.4$ while \cfg{B}, \cfg{C} and \cfg{C$^\prime$} remain period-1 to
$E=29$; at $\nhalf=8$ both kinetic configurations and HLLC give period-4 by
$E=28.0$ and their first period doublings differ by one sample. The result
is consistent with \cref{sec:audit}: at $\nhalf=4$ the reaction-zone
indicator is within \SI{25}{\percent} of threshold, so whether the face
value or the cell-neighbourhood maximum is used determines whether
dissipation enters the reaction zone; at $\nhalf=8$ the margin is a factor of
two and the distinction has no effect. The difference between the fluxes,
which \cref{sec:nu} puts at \SI{10}{\percent} in diffusivity at
$k\Delta x\approx0.1$ and \SIrange{2}{6}{\percent} at $k\Delta x\approx1$, is
not resolved by this test at either resolution.

\subsection{The equilibrium branch is stable un-gated; its Riemann-solver analogue is not}
\label{sec:ungated}

The equilibrium branch alone (configuration \cfg{E}, $\sigma\equiv0$) was
integrated at $E=28$, $\nhalf=8$ for $200\,\tc$; the central/HLLC blend
(\cfg{F}) was run un-gated on the same case and gated over the 41 activation
energies of the $\nhalf=8$ ladder.

\cfg{E}, with no dissipation at any face including those at the shock,
integrates the detonation without failure. \cfg{F} fails after 26 time steps
un-gated and, gated by \cref{eq:Kn,eq:gate}, fails in 39 of 41 integrations
to $3183\,\tc$, typically near $500\,\tc$; configuration \cfg{A} completed
all 351 calculations of \cref{sec:bif8}.

$\FI$ is the Euler flux of an upwind-assembled equilibrium state rather than
a central average, and retains sufficient directional information to remain
stable at a Mach~5.5 shock; \cref{sec:verif} shows the same flux converging
on the Sod problem and resolving a contact in fewer cells than HLLC, so the
stability is not obtained through additional diffusion. \Cref{sec:verif}
shows the same contrast for \cfg{F}, which is non-convergent on the Sod
problem and odd--even unstable on the contact and on the slowly moving
shock, with grid-scale post-shock pressure content three orders of magnitude
above that of \cfg{A} (\cref{tab:slowshock}). The arithmetic mean of the
physical fluxes is one choice of non-dissipative branch; a Roe-averaged or
low-dissipation HLLC branch has not been tested.

\subsection{Every regime of the nonlinear dynamics is reproduced; the pulsation period is not resolved}
\label{sec:dynamics}

The nonlinear time-series analysis of \citet{AitAbderrahmane2011}, who
characterised the same model at 128 points per $\lhalf$ by the
shock-pressure waveform, the delay-embedded attractor and its correlation
dimension $D_2$ at nine activation energies, was applied to the $\nhalf=8$
histories of \cref{sec:bif8}: resampling at $0.1\,\tc$, the interval
$t>1000\,\tc$, delay $\tau$ from the first zero of the autocorrelation, and
$D_2$ by the Grassberger--Procaccia correlation integral with a Theiler
window of one pulsation (Appendix~\ref{app:dynamics}). Because the cascade at
$\nhalf=8$ is displaced upward (\cref{sec:bif8}), each regime of the
reference is compared with the $\nhalf=8$ calculation of the \emph{same
regime}, located in the $\Delta E=0.02$ sweep by the self-similarity
criterion. The pulsation period of the period-1 cycle at $E=27$ was computed
at $\nhalf=4$, 8, 16 and 32.

Every regime of the reference sequence is found at $\nhalf=8$, in the same
order---period-1, -2, -4 and -8 cycles, the noisy limit cycles beyond the
accumulation point, a period-3 window with its own doubling to period-6, and
chaos---with shock-pressure envelopes within $3\,p_0$ (\SI{5}{\percent}) of
the reference up to $E=28.3$ and within \SI{8}{\percent} at $E=30$, and with
correlation dimensions of the periodic attractors within $0.2$ of unity
(\cref{tab:dynamics}). The pulsation period is the one quantity of the cycle
that $\nhalf=8$ does not resolve: it is \SI{9}{\percent} long at $\nhalf=8$
and \SI{2}{\percent} at 16, converging at second order to $11.98\,\tc$.

\begin{table}[H]
\centering
\caption{Regime-matched comparison with the 128-point calculations of
\citet{AitAbderrahmane2011} (``Ng''). $E$ at which each regime is found;
envelope of the shock pressure $p_s/p_0$ over the saturated cycle;
correlation dimension $D_2$ (Ng: their Table~1; here: median over embedding
dimensions 14--20, range in parentheses). Ng's envelopes are read from their
published waveforms to about $\pm2$.}
\label{tab:dynamics}
\small
\begin{tabular}{@{}lccccccc@{}}
\toprule
 & \multicolumn{2}{c}{$E$} & \multicolumn{2}{c}{$p_s/p_0$ envelope} & \multicolumn{2}{c}{$D_2$} \\
\cmidrule(lr){2-3}\cmidrule(lr){4-5}\cmidrule(lr){6-7}
Regime & Ng & $\nhalf=8$ & Ng & $\nhalf=8$ & Ng & $\nhalf=8$ \\
\midrule
period-1          & 27.0  & 27.00 & 35--57  & 36--58  & 1.01 & 1.19 (1.18--1.22) \\
period-2          & 27.4  & 27.40 & 34--61  & 34--62  & 0.99 & 1.07 (1.07--1.09) \\
period-4          & 27.8  & 28.00 & 33--66  & 32--69  & 1.02 & 0.92 (0.91--0.92) \\
period-8          & 27.82 & 28.08 & 33--67  & 32--70  & 1.03 & 1.35 (1.34--1.37) \\
noisy limit cycle & 28.0  & 28.12 & 33--70  & 32--71  & 2.00 & 1.90 (1.88--1.94) \\
noisy limit cycle & 28.1  & 28.20 & 32--72  & 32--72  & 2.93 & 2.03 (1.98--2.06) \\
period-3 window   & 28.2  & 28.66 & 32--74  & 30--78  & 1.05 & 1.07 (1.05--1.07) \\
chaotic           & 28.3  & 28.30 & 32--77  & 31--73  & 1.60 & 2.25 (2.20--2.39) \\
chaotic           & 30.0  & 30.00 & 25--110 & 26--101 & 2.84 & 2.58 (2.38--2.63) \\
\bottomrule
\end{tabular}
\end{table}

\paragraph{Regimes and attractors.} The period-3 window lies at
$E=28.60$--$28.72$ (Ng: $28.2$) and its period-6 doubling at
$28.74$--$28.82$. The correlation dimension of the periodic attractors is
$0.92$--$1.19$ against the reference $0.99$--$1.05$ and the exact value of
unity for a limit cycle; the excess over unity measures the scatter of the
trajectory about the cycle, which is at most $0.05$ in the 128-point
calculations and $0.2$ here ($0.35$ for the period-8 cycle at $E=28.08$, two
sampling intervals below the accumulation point). For the non-periodic
states the dimensions are $1.9$--$2.6$ against $1.6$--$2.9$: the same class
of non-integer attractor, but the values are not compared individually
because the estimates were still increasing with embedding dimension at
$m=20$ (Appendix~\ref{app:dynamics}).

\paragraph{Period.} At $E=27$ the period of the period-1 cycle is
$13.95$, $13.08$, $12.26$ and $12.05\,\tc$ at $\nhalf=4$, 8, 16 and 32 (the
last two from calculations to $1500\,\tc$, the period evaluated after
$500\,\tc$); the successive differences between $\nhalf=8$, 16 and 32 are in
the ratio $3.9$, i.e.\ second-order convergence, and Richardson
extrapolation gives $11.98\,\tc$. The envelope of the same cycle is within
\SI{2}{\percent} at $\nhalf=8$ ($p_{\max}/p_0=57.5$, $56.4$, $56.0$ at
$\nhalf=8$, 16, 32). The period at $\nhalf=8$ is the same for HLLC
(\cfg{B}, $13.07$) and for the cell pre-pass (\cfg{C}, $13.09$), so the
excess is a property of the resolution and not of the flux or the sensor. A
tabulated reference period for this model is not available to us; the
waveform of \citet{AitAbderrahmane2011} at $E=27$ is consistent with a period
of $11$--$12\,\tc$ but cannot be read more precisely.

\subsection{Summary: error against resolution}
\label{sec:summary}

\Cref{tab:summary} collects, for configuration \cfg{A}, the error of each
quantity measured in this section at every resolution at which it was
computed. It is the table from which the resolution required for a given
purpose can be read: the regime and the thresholds to within $0.1$--$0.3$ in
$E$ at $\nhalf=8$, the pulsation frequency to within a few per cent only at
$\nhalf\ge16$.

\begin{table}[H]
\centering
\caption{Error against resolution, configuration \cfg{A}. Errors in $E$ are
absolute; the others are relative. References: the shock-fitted values of
\citet{Henrick2006} for the thresholds and interval ratios; the
Richardson-extrapolated limit $11.98\,\tc$ for the period; the $\nhalf=32$
value for the peak pressure; \citet{AitAbderrahmane2011} for $D_2$. A dash
marks a quantity not computed at that resolution. \textsuperscript{a}\,At
$\nhalf=4$, $E=27$ lies only $0.44$ above that resolution's own onset, so
the cycle is not fully developed. \textsuperscript{b}\,$0.35$ for the
period-8 cycle at the accumulation point.}
\label{tab:summary}
\small
\setlength{\tabcolsep}{4pt}
\begin{tabular}{@{}p{0.30\textwidth}cp{0.10\textwidth}p{0.12\textwidth}p{0.09\textwidth}p{0.09\textwidth}@{}}
\toprule
Quantity & Reference & $\nhalf=4$ & $\nhalf=8$ & $\nhalf=16$ & $\nhalf=32$ \\
\midrule
Stability boundary $E_0$ & 25.265 & $+1.29$ & $-0.13$ & $+0.11$ & $+0.08$ \\
First doubling $E_1$ & 27.1875 & $\approx+1.2$ & $+0.11$ & --- & --- \\
Deeper thresholds $E_2$--$E_4$ & \cref{tab:reference} & --- & $+0.22$--$0.27$ & --- & --- \\
Interval ratios $\delta_1$, $\delta_2$ & 3.86, 4.26 & --- & $-7$, $-12$\,\% & --- & --- \\
Regime at $E=27.82$ & period-8 & period-1 & period-2 & --- & --- \\
Pulsation period, $E=27$ & $11.98\,\tc$ & $+16$\,\% & $+9$\,\% & $+2$\,\% & $+0.6$\,\% \\
Peak pressure of that cycle & $56.0\,p_0$ & $-14$\,\%\textsuperscript{a} & $+3$\,\% & $+1$\,\% & ref. \\
Envelope of each regime & Ng & --- & $\le5$\,\% & --- & --- \\
$|D_2-1|$, periodic attractors & $\le0.05$ & --- & $\le0.2$\textsuperscript{b} & --- & --- \\
Extent of dissipated region & 0 & $1.00\,\lhalf$ & $0.38\,\lhalf$ & $0.19\,\lhalf$ & --- \\
\bottomrule
\end{tabular}
\end{table}

\section{Two-dimensional demonstration: a cellular detonation}
\label{sec:twod}

\begin{figure}[H]
\centering
\includegraphics[width=\textwidth]{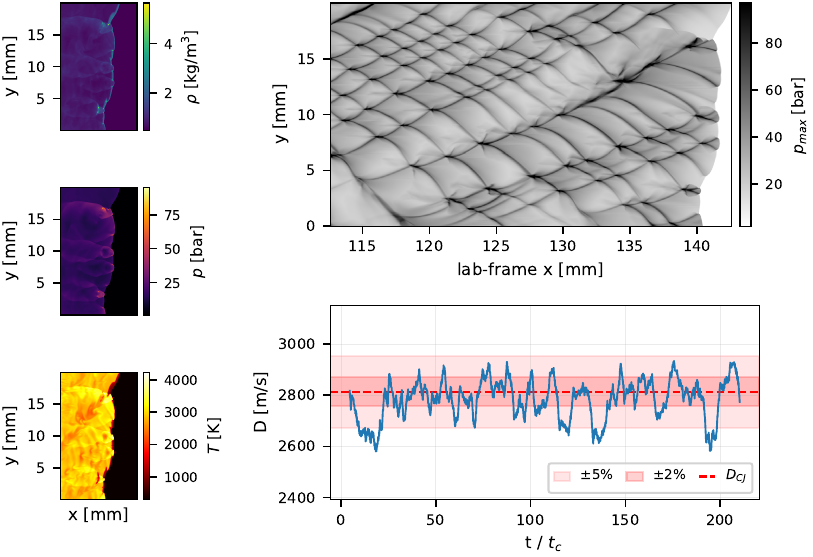}
\caption{Two-dimensional cellular detonation, configuration of
\citet{Taileb2020}, $\nhalf=4$, configuration \cfg{A}. Left: density,
pressure and temperature in a window about the wave at $t=210\,\tc$; top
right: maximum-pressure record over the last \SI{30}{\milli\metre} of
propagation; bottom right: lead-shock speed against time, with $\DCJ$ and the
$\pm2$ and \SI{\pm5}{\percent} bands.}
\label{fig:twod}
\end{figure}

The one-dimensional study fixes what the scheme does at a given $\nhalf$; it
does not show that the scheme produces the multidimensional structure of a
detonation. As a demonstration, the configuration of Taileb,
Melguizo-Gavilanes \& Chinnayya \citep{Taileb2020} was run with the recipe of
configuration \cfg{A}: stoichiometric hydrogen--oxygen at
$p_0=\SI{100}{\kilo\pascal}$, $T_0=\SI{295}{\kelvin}$, described by the
single-step Arrhenius model calibrated in that paper ($\gamma=1.33$,
$W=\SI{12}{\gram\per\mole}$, $Q=\SI{4.80}{\mega\joule\per\kilogram}$,
$E_a/R_u=\SI{11277}{\kelvin}$, $A=\SI{1.1e9}{\per\second}$), for which the
steady ZND solution gives $\DCJ=\SI{2813}{\metre\per\second}$ and
$\lhalf=\SI{102}{\micro\metre}$. The channel is \SI{20}{\milli\metre} high
with slip walls; a \SI{30}{\milli\metre} window of it is computed on a
uniform mesh of $1174\times782$ cells, $\Delta x=\lhalf/4=\SI{25.6}{\micro\metre}$
($\nhalf=4$), one cell wide in $z$. The window follows the wave by
shock-tracking recycling of the state: when the lead shock reaches
\SI{75}{\percent} of the window the field is shifted upstream by half the
window and the vacated cells are refilled with the fresh state; eight such
events occurred over $210\,\tc$ ($\tc=\lhalf/\sqrt{RT_0}=\SI{226}{\nano\second}$),
i.e.\ \SI{47}{\micro\second} and \SI{133}{\milli\metre} of propagation. The
initial condition is the ZND profile with a five-mode transverse perturbation
of the shock position of amplitude \SI{200}{\micro\metre}; MUSCL--van~Albada
reconstruction, $\mathrm{CFL}=0.4$, chemistry by
operator splitting with RK4 integration. \Cref{fig:twod} shows the density, pressure and
temperature fields at the end of the calculation, the maximum-pressure record
(numerical soot foil) over the last \SI{30}{\milli\metre}, and the history of
the lead-shock speed.

The wave develops the cellular structure of the usual form---transverse
waves, triple-point tracks and an irregular fish-scale record---and
propagates at the Chapman--Jouguet speed: after the initial transient of
about $20\,\tc$ the lead-shock speed oscillates about $\DCJ$ within
\SI{\pm5}{\percent} and within \SI{\pm2}{\percent} over most of the record,
and in a companion run of the same case to $91\,\tc$ the mean speed over the
second half was $0.998\,\DCJ$.

The cell width was measured from the soot foil of \cref{fig:twod} by the
method of Appendix~\ref{app:cells}. A cell is the diamond bounded by two
trajectories of each triple-point family, so its transverse size is the
distance between adjacent trajectories of the \emph{same} family; that
distance is measured directly on the record, because a trajectory is a long
continuous feature whereas an individual collision site may be missed. The two
families are separated by oriented matched filters---they lie at $+30$ and
$-25$ degrees, the pattern being sheared---and their trajectories are counted
along vertical cuts every \SI{0.25}{\milli\metre}, which gives 1694
individual cell widths.

\begin{figure}[H]
\centering
\includegraphics[width=0.62\textwidth]{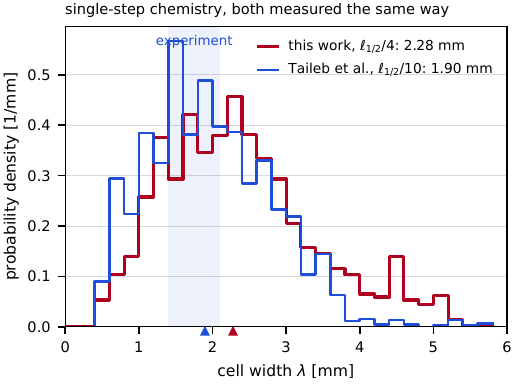}
\caption{Cell-width distributions for single-step chemistry, both measured by
the method of Appendix~\ref{app:cells}: the present calculation at
$\Delta x=\lhalf/4$ and the soot foil published by \citet{Taileb2020} for the
same mixture and the same chemical model at $\lhalf/10$. Triangles mark the
medians; the band is the experimental range quoted by those authors. Only the
mesh differs between the two distributions.}
\label{fig:cellhist}
\end{figure}

The distribution (\cref{fig:cellhist}) has median
$\lambda=\SI{2.28}{\milli\metre}$ with interquartile range
\SIrange{1.61}{2.91}{\milli\metre}: nine cells across the
\SI{20}{\milli\metre} channel, $\lambda/\lhalf=22$. The two families are
measured independently and agree to \SI{8}{\percent}
($2.35$ and \SI{2.17}{\milli\metre}), which is the check that the geometry has
been read correctly, and the median is stable along the window
(\SIrange{2.17}{2.43}{\milli\metre} over \SI{5}{\milli\metre} bands). The cell
length implied by the two family angles is \SI{4.4}{\milli\metre}, an aspect
ratio of $1.9$.

A cell width depends on who measures it and how, so the same method was
applied to the soot foils published by \citet{Taileb2020} (their Fig.~5),
measured from the figures themselves at the resolution at which they were
drawn. For their three chemical models it returns $1.90$, $1.50$ and
\SI{1.10}{\milli\metre}, reproducing from the figures alone both the
\SIrange{0.9}{1.9}{\milli\metre} those authors quote and the ordering they
report, detailed chemistry giving the smallest cells. The measurement is
therefore calibrated against the reference it is compared with.

The comparison itself is made with their single-step calculation alone---the
same chemical model as here, measured the same way, so that only the mesh
differs (\cref{fig:cellhist}, \cref{tab:cells}). The present value is
\SI{20}{\percent} larger: \SI{2.28}{\milli\metre} at $\Delta x=\lhalf/4$
against \SI{1.90}{\milli\metre} at $\lhalf/10$, two and a half times the
spacing. The direction is the one expected of an under-resolved front, the
two distributions overlap over their whole width, and the present spread is
the wider, so the computed pattern is at least as irregular as theirs. Against
the experimental range the present median is \SI{9}{\percent} above the upper
bound, while their single-step value lies inside it.

\begin{table}[H]
\centering
\caption{Detonation cell width of the two-dimensional case, for
stoichiometric hydrogen--oxygen at \SI{100}{\kilo\pascal}. The upper block is
quoted from \citet{Taileb2020}; the lower block is the single-step comparison,
measured here by the method of Appendix~\ref{app:cells} from the present soot
foil and from the single-step panel of Fig.~5 of that reference, with the
interquartile range in brackets.}
\label{tab:cells}
\small
\begin{tabular}{@{}llcc@{}}
\toprule
 & chemistry & $\Delta x$ & $\lambda$ (mm) \\
\midrule
\multicolumn{4}{@{}l}{\emph{quoted by \citet{Taileb2020}}}\\
\quad experiment & --- & --- & 1.4--2.1 \\
\quad their calculations & three models & $\lhalf/10$ & 0.9--1.9 \\[3pt]
\multicolumn{4}{@{}l}{\emph{measured here, same model and same method}}\\
\quad \citet{Taileb2020}, Fig.~5 & single-step & $\lhalf/10$ & 1.90 [1.37--2.51] \\
\quad present, configuration \cfg{A} & single-step & $\lhalf/4$ & 2.28 [1.61--2.91] \\
\bottomrule
\end{tabular}
\end{table}

The steady integrator of \cref{sec:model} gives $\lhalf=\SI{102}{\micro\metre}$
for these parameters against the \SI{91}{\micro\metre} quoted in
Ref.~\citep{Taileb2020} for the same definition, a \SI{12}{\percent}
difference; in units of each paper's own $\lhalf$ the present cell width is
$22$ against their $21$.

\begin{table}[H]
\centering
\caption{Detonation cell width of the two-dimensional case against the
experimental and computed values reported for the same mixture
(stoichiometric hydrogen--oxygen at \SI{100}{\kilo\pascal}) by
\citet{Taileb2020}. The present entry is the median of 1694 cell widths
measured from the soot foil of \cref{fig:twod} by the method of
Appendix~\ref{app:cells}, with the interquartile range in brackets; $\lambda/\lhalf$ uses each source's own
half-reaction length (\SI{91}{\micro\metre} for Ref.~\citep{Taileb2020},
\SI{102}{\micro\metre} here).}
\label{tab:cells}
\small
\begin{tabular}{@{}lcccc@{}}
\toprule
 & resolution & $\lambda$ (mm) & cells across \SI{20}{\milli\metre} & $\lambda/\lhalf$ \\
\midrule
Experiment \citep{Taileb2020} & --- & 1.4--2.1 & 10--14 & 15--23 \\
\citet{Taileb2020}, three chemical models & $\lhalf/10$ & 0.9--1.9 & 11--22 & 10--21 \\
Present, configuration \cfg{A} & $\lhalf/4$ & 2.3 [1.6--2.9] & 9 & 22 \\
\bottomrule
\end{tabular}
\end{table}

The calculation therefore establishes three things: the gate behaves in two
dimensions as in one, the dissipative branch being applied at the shock faces
only; the scheme sustains a cellular detonation at four cells per
half-reaction length; and at that resolution the propagation speed is
reproduced to a few per cent and the cell width within \SI{20}{\percent} of the same chemical model
measured the same way at two and a half times the resolution
(\cref{tab:cells}). A
resolution study of the cell width is part of the work outlined in
\cref{sec:outlook}. The field data of this calculation were not retained; the
cell measurement is made on the published soot-foil raster of
\cref{fig:twod}, at the resolution at which it was drawn.

\section{Discussion}
\label{sec:discussion}

\subsection{Origin of the gains}
\label{sec:origin}

Three observations fix what the results do and do not attribute to the
kinetic flux. First, at $\nhalf=8$ the gated kinetic flux and HLLC give the
same stability boundary and the same cascade (\cref{sec:attribution}), so the
recovery of the reference dynamics at eight cells is not a property of the
kinetic flux: the un-dissipated reaction zone that \cref{sec:audit} shows
for the gated scheme is evidently also well enough approximated by HLLC with
the same reconstruction at this resolution. Second, at $\nhalf=4$ the onset
moves with the support of the sensor and not with the flux
(\cref{sec:attribution}); the mechanism is the entry of dissipation into the
reaction zone, predicted by \cref{eq:Knrz} and measured in \cref{sec:audit}.
Third, the gate is usable only because the un-gated branch is stable at a
shock (\cref{sec:ungated}); the kinetic equilibrium flux has this property and
its Riemann-solver analogue does not. The contribution of the kinetic
formulation is therefore a non-dissipative branch that may safely be applied
at every face not containing a discontinuity, and the contribution of the
gate is to confine the dissipative branch to the faces that do. The isolated
contact of \cref{sec:contact} exhibits the same decomposition on a problem
with an exact solution.

\subsection{Computational cost}
\label{sec:cost}

The face-local gate removes from the time step a sweep over all cells, a
mesh-sized auxiliary array, the read-after-write dependency between that sweep
and the face loop, and, in parallel, the synchronisation between them; it is
evaluated from states already loaded by the flux kernel. On an accelerator the
difference is between one fused kernel and two kernels separated by a
device-wide barrier.

\Cref{tab:cost} gives the measured cost on a processor. Two cases were timed:
the two-dimensional Riemann problem of \cref{sec:riemann2d} at
$1000\times1000$ cells, in which the inviscid flux and the sensor are most of
the work, and the detonation of \cref{sec:bif8} at $\nhalf=8$ to
$200\,\tc$, in which the chemistry dominates the step. Each configuration was
run twice back to back on an otherwise idle eight-core processor and the
shorter time is quoted; the repetitions differ by \SIrange{2}{16}{\percent},
which sets the resolution of the comparison.

\begin{table}[H]
\centering
\caption{Measured cost of the three configurations on an Apple M1 (eight
cores, the C++ parallel algorithms over all of them). Shorter of two
repetitions; the run-to-run scatter is \SIrange{2}{16}{\percent}.}
\label{tab:cost}
\small
\begin{tabular}{@{}lccccc@{}}
\toprule
 & \multicolumn{3}{c}{wall time (s)} & \multicolumn{2}{c}{ratio} \\
\cmidrule(lr){2-4}\cmidrule(lr){5-6}
Case & \cfg{A} & \cfg{B} & \cfg{C} & \cfg{A}/\cfg{B} & \cfg{A}/\cfg{C} \\
\midrule
Two-dimensional Riemann, $10^6$ cells, 1029 steps & 251.6 & 246.6 & 307.1 & 1.02 & 0.82 \\
Detonation, $\nhalf=8$, $200\,\tc$, 34\,510 steps & 26.0 & 24.2 & 26.4 & 1.07 & 0.98 \\
\bottomrule
\end{tabular}
\end{table}

The gated kinetic flux and HLLC cost the same to within the scatter of the
measurement: \SI{2}{\percent} apart on the inert problem and
\SI{7}{\percent} on the reacting one, where the flux is a small part of a
step dominated by the chemistry. The kinetic flux therefore carries no cost
penalty at equal order and stencil, which is consistent with the
\SI{6.7}{\percent} per step that Yang \emph{et al.} \citep{Yang2019} report
for their multicomponent viscous solver against AUSM$^{+}$. The difference
that does exceed the scatter is between the two sensors on the large
problem: the face-local gate is \SI{18}{\percent} cheaper per step than the
cell pre-pass at $10^6$ cells, which is the price of the extra cell sweep,
the auxiliary array and the barrier; on the $800$-cell detonation, where that
sweep is negligible, the two are within \SI{2}{\percent}. The implementation
is written against the C++ standard parallelism model and compiles for GPU
execution without source changes, in the manner of
Ref.~\citep{LattCoreixasBeny2021}, but the examples used here were not
built for the device and no accelerator timing is claimed yet
(\cref{sec:outlook}).

\subsection{Limitations}
\label{sec:limitations}

\emph{The displacement of the deep cascade is unexplained.} No mechanism has
been isolated for the upward displacement of the thresholds beyond $E_1$
(\cref{sec:bif8}). The cascade was mapped at $\nhalf=8$; a convergence rate
for $E_1$--$E_4$ would require the same map at a second resolution, which is
not reported here.

\emph{The stability boundary is converged to $\pm0.1$ and not better.} The
error changes sign between $\nhalf=8$ and 16 and decreases slowly thereafter
(\cref{sec:E0refine}); whether the residual at $\nhalf=32$ vanishes with
further refinement is not established.

\emph{The attribution rests on one marginal resolution.} The separation
between configurations is observed at $\nhalf=4$ and absent at 8; the
single-variable control \cfg{C$^\prime$} was run at $\nhalf=4$ only, and the
behaviour between the two resolutions, and at the coarser ones that
multidimensional calculations impose, is not known.

\emph{The pulsation period is not resolved at $\nhalf=8$.} A calculation that
needs the pulsation frequency, rather than the regime and the amplitude,
needs $\nhalf\ge16$ with this scheme (\cref{sec:dynamics}).

\emph{Cell-crossing noise is measured but not attributed.} The kinetic
branches are noisier than HLLC on a slowly moving shock
(\cref{sec:slowshock}), in the direction of the downward displacement of the
onset at $\nhalf=8$, but no quantitative link between the two has been
established.

\emph{The validation is one-dimensional and inviscid.} The two-dimensional
calculation of \cref{sec:twod} is at a single resolution, so the cell width
quoted there carries the error of that resolution and its convergence is not
shown; the carbuncle instability
\citep{Quirk1994,PandolfiDAmbrosio2001}, which cannot occur in one dimension,
has not been tested with the present gate. Physical diffusion is absent
throughout; Romick \emph{et al.} \citep{Romick2012} show that the reactive
Navier--Stokes equations are the better-posed model once diffusive and
reactive scales are comparable, and the computed thresholds are not physical
predictions.

\subsection{Future work}
\label{sec:outlook}

Three lines of work follow directly from the results.

\emph{Adaptive refinement, on every test of this paper.} \Cref{tab:audit}
shows the dissipated set to be three or four faces at the leading shock at
every resolution, so the accuracy of the computed dynamics depends on
$\Delta x$ in the reaction zone through truncation error and on $\Delta x$ at
the shock only through the width of a layer of fixed cell count. Refinement
confined to a band around the front therefore shrinks the only artificially
dissipated region in proportion to the refinement ratio, and in the limit
reproduces the condition---a dissipated layer of vanishing width with the
smooth flow behind it integrated by a non-dissipative scheme---under which
Henrick \emph{et al.} \citep{Henrick2006} and Romick \emph{et al.}
\citep{Romick2012} obtained the reference values by shock fitting on a moving
grid. The indicator \cref{eq:Kn} is evaluated at every face at every step and
is available without further cost as the refinement criterion, the use
Thorimbert \emph{et al.} \citep{Thorimbert2022} originally made of the
population-based sensor; refining and dissipating on one criterion
guarantees that the two regions coincide. The inert suite, the stability
boundary, the cascade, the nonlinear-dynamics comparison and the
two-dimensional case will be repeated with such refinement, to determine
whether the locally refined calculation reproduces the uniform one at the
same effective $\nhalf$, how the gate behaves at coarse--fine faces, and what
the refinement costs.

\emph{Performance.} \Cref{sec:cost} measures the cost on a CPU. The
device timing, and the cost per unit of accuracy in $E_0$, will be reported
with the refinement results.

\emph{Two and three dimensions.} The multidimensional case requires that a
grid-aligned strong shock not develop the carbuncle instability
\citep{Peery1988,Quirk1994,PandolfiDAmbrosio2001}, which is aggravated by low
transverse dissipation. $\FII$ is a flux-vector splitting, a class with known
resistance to the instability \citep{Liou2000}, and is applied by the gate at
the faces containing the shock; Yang \emph{et al.} \citep{Yang2019} report
carbuncle-free behaviour of the multicomponent LBFS on a blunt body at
Mach~6.98. The tests to be run are Quirk's odd--even decoupling of a planar
Mach-6 shock in a duct with a perturbed centreline, whose figure of merit, the
growth rate of the transverse mode, is quantitative and admits the factorial
design of \cref{sec:attribution}, and a blunt-body bow shock at Mach~20; the cellular case of \cref{sec:twod} will be repeated at $\nhalf=8$ and 16
to establish the convergence of the cell width measured there. The framework is
three-dimensional and the calculation of \cref{sec:twod} was performed on a
one-cell-thick three-dimensional mesh, so the extension to three dimensions
requires no further development of the scheme.

\emph{Flame acceleration and transition.} The problems that motivate the
programme---a diffusion-controlled flame, its acceleration, and the
transition to detonation---bring in the viscous, diffusive and multispecies
terms that the inviscid calculations of this part leave aside; the gate acts
on the inviscid flux only and is unchanged by them. The same tests, with
reference solutions where they exist, will be reported for those problems in
the parts that follow.

\section{Conclusions}
\label{sec:conclusions}

\begin{enumerate}[leftmargin=1.8em,itemsep=4pt]
\item \emph{Why a kinetic flux.} The equilibrium branch of the lattice
  Boltzmann flux solver is stable at a shock when used alone; the
  arithmetic-mean central flux, its Riemann-solver analogue, is not, un-gated
  or gated, on inert problems or on the detonation. That admissibility of the
  un-gated branch is what a face-local gate depends on.
\item \emph{What the gate does.} A binary, face-local non-equilibrium
  indicator confines the artificial dissipation to three or four faces at the
  leading shock at every mesh spacing, never opens in the reaction zone, and
  does not chatter.
\item \emph{How much resolution it buys.} \Cref{tab:summary} gives the error
  of every quantity at every resolution computed. At eight cells per
  half-reaction length, against the 20 of the shock-fitted reference and the
  40--128 of published shock capturing, the stability boundary, the first
  period doubling, every regime of the nonlinear-dynamics reference and the
  envelopes of its attractors are reproduced; the deeper thresholds are
  displaced upward by $0.2$--$0.3$ and the pulsation period is \SI{9}{\percent}
  long, converging at second order.
\item \emph{What is responsible.} Changing only the support of the sensor at
  four cells per half-reaction length moves the computed onset by $0.35$;
  changing the flux with the support fixed moves it by $0.01$. The gain at
  marginal resolution is produced by the support of the sensor.
\item \emph{Two dimensions.} The same scheme sustains a cellular
  hydrogen--oxygen detonation at $\nhalf=4$, propagating within
  \SI{5}{\percent} of the Chapman--Jouguet speed and with a median cell width of \SI{2.28}{\milli\metre} over 1694 measured
  spacings. The same measurement applied to the soot foil published for the
  same mixture and the same chemical model returns \SI{1.90}{\milli\metre} at
  two and a half times the resolution, so the cell width is over-predicted by
  \SI{20}{\percent} on this mesh.
\item \emph{What is not established.} The stability boundary is converged to
  $\pm0.1$ and no further over four resolutions; the displacement of the deep
  cascade is unexplained; the cell width of the two-dimensional case is
  quoted at a single resolution. These, the effect of adaptive refinement on
  every result above, the measured cost, and the flame-acceleration and
  transition problems that motivate the programme are the subject of the
  parts that follow.
\end{enumerate}

\section*{Acknowledgements}
KRAFT, and the work reported here, were developed at Strawhat CFD. The
questions addressed are, "how a low-order scheme fares on the canonical
detonation-dynamics problem?", and "why?". These are the kind of questions the detonation community
settles in the open literature, and the authors have chosen to publish the
results there rather than keep them in house. The calculations were run on a
desktop processor and on commodity cloud instances; no external funding was
received.

\section*{Data and code availability}
\label{sec:data}
The data behind every figure and table, and the Python scripts that produce
the figures and the numbers from them, are released with the paper as a
single archive: the shock-pressure histories of the detonation calculations
used in the text, the peak-value files of the complete activation-energy
sweeps at $\nhalf=4$, 8 and 16, the inert-verification and two-dimensional
Riemann-problem fields, the ZND reference profiles and their generator, and a
manifest tying each file to the statement in the text that it supports. Every
detonation figure regenerates from the archived peak data through
\path{plot_scripts/make_paper_figures.py}, and the inert suite regenerates
from source through \path{run_suite.sh} and \path{analyse_suite.py}. The
two-dimensional demonstration of \cref{sec:twod} is shown as a figure only;
its field data were not retained, and the cell-width statistics of
\cref{tab:cells} are reproduced from the published soot-foil raster by
\path{measure_cell_size.py}.
The KRAFT source is not released at this time; an open release is planned
once the framework is production-ready and its test suite complete.

\section*{Declaration of generative AI use}
A large language model (Claude, Anthropic) was used throughout the preparation
of this work: to structure, draft and edit the manuscript and its \LaTeX; to
write the Python scripts to plot and format the plots. The code-base, scheme, the questions the paper asks, the design of the
controlled comparisons and the interpretation of the results are the authors' work.
Every number in the text, every table and every figure was checked by the
authors against the data released with the paper, and the authors take full
responsibility for the content.

\bibliographystyle{unsrtnat}
\bibliography{refs}

\appendix

\section{Checks on the protocol}
\label{app:checks}

\paragraph{Recycling.} The change in the recorded maximum pressure across a
recycling event (largest $1.4\times10^{-2}\,\pN$ outside rapid transients,
$2.8\times10^{-3}$ to $1.3\times10^{-2}\,\pN$ over eleven consecutive events
at $E=28$, $\nhalf=8$) is of the same order as the sample-to-sample change
elsewhere in the history (median $4.2\times10^{-3}\,\pN$), so recycling is
not distinguishable in the signal from which the maxima are extracted.

\paragraph{Peak extraction.} The thresholds of \cref{tab:thresholds} are
insensitive to the width of the median filter over a factor of three.

\paragraph{Stability-boundary fit.} $R^2$ of the $A^2$ fit exceeds $0.98$ for
every $E_0$ reported ($0.985$--$0.999$, \cref{tab:E0refine,tab:ladder});
varying the fitting window between $0.3$ and $0.7$ in $E$ moves $E_0$ by less
than $0.02$; and the $\Delta E=0.1$ and $\Delta E=0.02$ sweeps give $E_0$ for
configuration \cfg{A} agreeing to $0.02$ ($26.58$ against $26.559$ at
$\nhalf=4$, $25.15$ against $25.140$ at $\nhalf=8$). The stated sensitivity of
the procedure is therefore $0.02$.

\paragraph{Diffusivity measurement.} Halving the mode amplitude
$\varepsilon$ changes $\nu_{\mathrm{num}}$ by less than one part in $10^4$
(entropy mode, $m=8$), so the measurement of \cref{sec:nu} is in the linear
regime.

\section{Nonlinear-dynamics gallery}
\label{app:dynamics}

\begin{figure}[H]
\centering
\includegraphics[width=\textwidth]{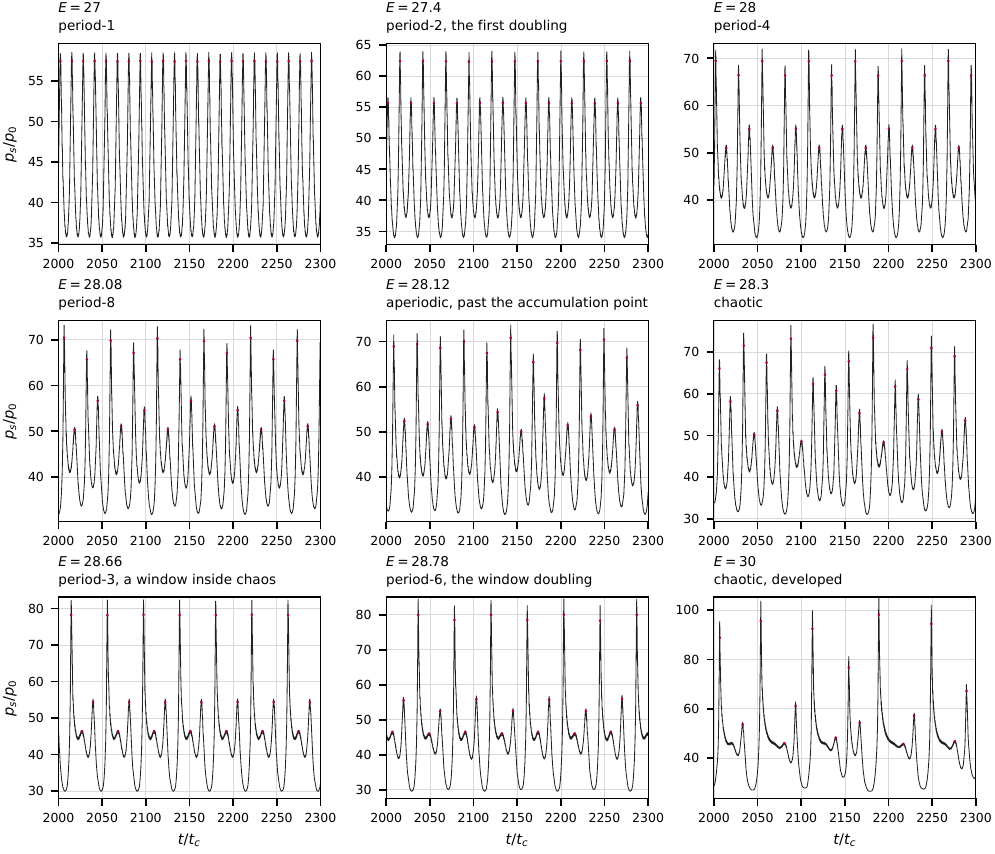}
\caption{The route to chaos at $\nhalf=8$, read across the panels: the limit
cycle, its first doubling, period-4 and period-8, the loss of periodicity just
past the accumulation point at $E=28.12$, chaos, the period-3 window at
$E=28.66$ with its own doubling to period-6, and developed chaos at $E=30$.
The activation energies are ours and the period in each title is the one the
criterion of \cref{sec:protocol} assigns; they are not the regime-matched
energies of \cref{tab:dynamics}, which lie too close together for the
waveforms to be told apart. These are the raw records---every sample as
written by the solver over $300\,\tc$, no resampling, no median filter and no
smoothing, so the cell-crossing content of \citet{Quirk1994} is visible on the
pulses themselves---and each panel is scaled to its own data so that the
distinct peak levels of each orbit separate. Points mark the maxima from which
the period is assigned, taken from the processed series.}
\label{fig:dyn_series}
\end{figure}

\Cref{fig:dyn_series} shows the cascade at $\nhalf=8$ in the raw records, at
our own activation energies. The four figures after it are the regime-matched
set behind \cref{tab:dynamics}, at the activation energies of that table
(configuration \cfg{A} throughout). Processing: the waveforms of \cref{fig:dyn_series} are the raw records; for
every other panel the shock-pressure history is resampled at $T_s=0.1\,\tc$ by
linear interpolation over $t\in[1000,3183]\,\tc$;
before differentiation and embedding it is smoothed with a Gaussian kernel
of standard deviation $0.3\,\tc$, which removes the cell-crossing content at
period $\Delta x/D\approx0.04\,\tc$ without affecting the pulsation
($T\approx13\,\tc$); pressure is reported as $p_s/p_0$ with
$p_0=\rho_0RT_0=\SI{101325}{\pascal}$, the units of
\citet{AitAbderrahmane2011}, in which $p_N/p_0=42.06$. The delay $\tau$ is
the first zero of the autocorrelation of the mean-removed series
($3.1$--$3.5\,\tc$; $4.4$ in the period-3 window, $5.8$ at $E=30$; Ng:
$2.2$--$3$). The correlation integral $C_m(r)$ uses the Chebyshev norm, 2000
reference points, embedding dimensions $m=1$--$20$ and a Theiler window of
one pulsation; $D_2(m)$ is the slope of $\log C_m$ against $\log r$ over
$3\times10^{-4}<C_m<3\times10^{-2}$, and the value quoted in
\cref{tab:dynamics} is the median over $m=14$--$20$. \citet{AitAbderrahmane2011}
additionally rotate the embedding by a singular-value decomposition, which is
not done here. Script: \path{plot_scripts/plot_dynamics.py --match}.

\begin{figure}[H]
\centering
\includegraphics[width=\textwidth]{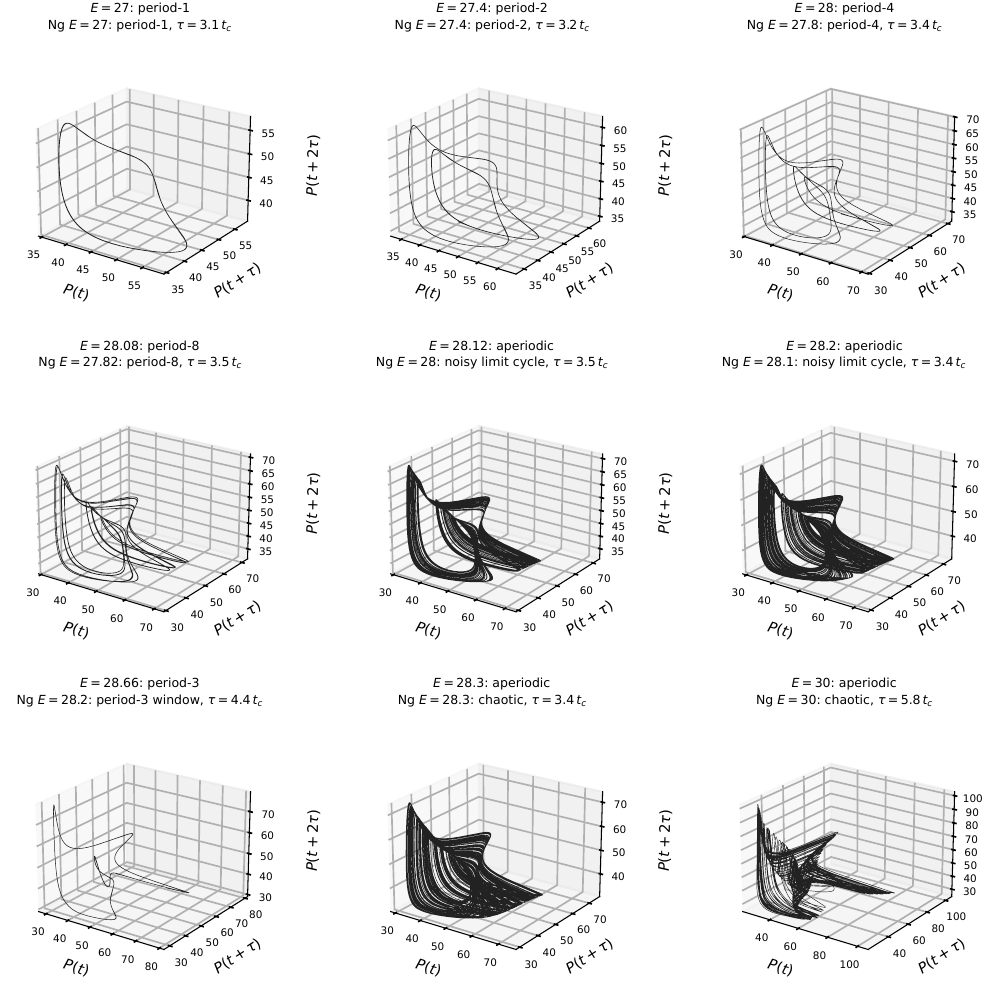}
\caption{Delay-embedded attractors $(P(t),P(t+\tau),P(t+2\tau))$, the
representation of \citet{AitAbderrahmane2011}, over $t\in[1400,3183]\,\tc$.
The limit cycles appear as one, two, four, eight and three loops, the noisy
limit cycles as bands around the loops, the chaotic states as filled
sheets.}
\label{fig:dyn_embed}
\end{figure}

\begin{figure}[H]
\centering
\includegraphics[width=\textwidth]{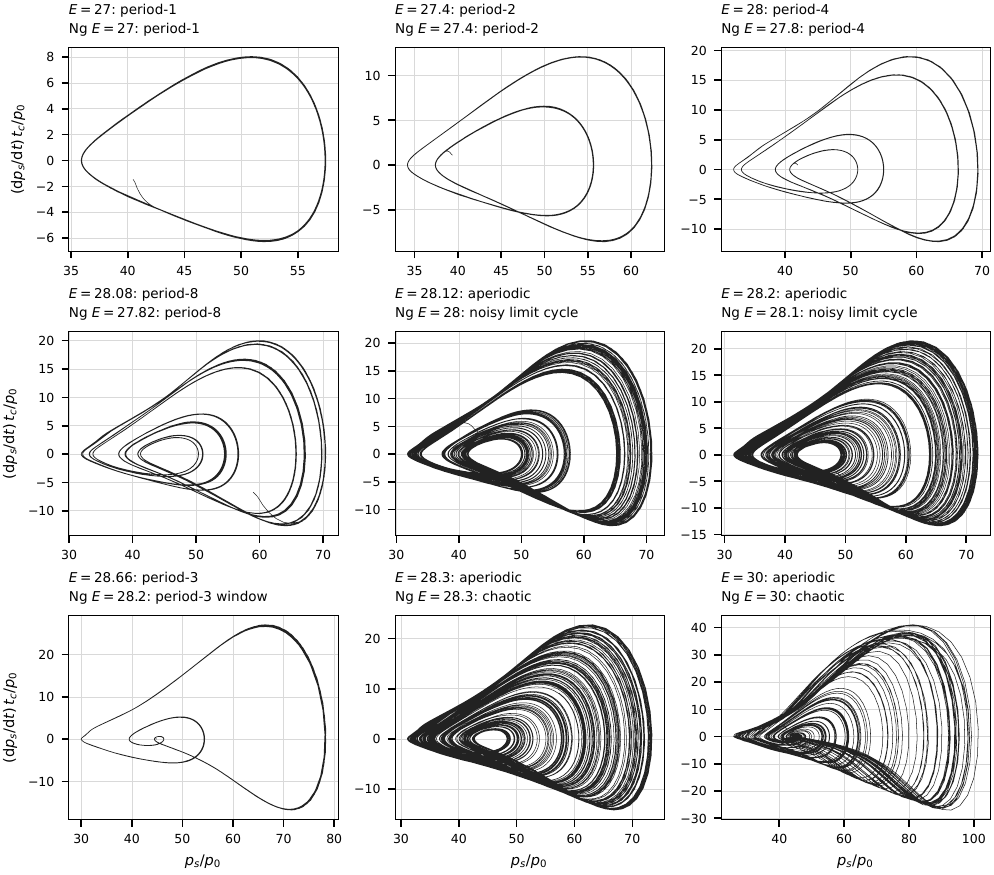}
\caption{Phase portraits $(p_s,\mathrm{d}p_s/\mathrm{d}t)$ of the same
states.}
\label{fig:dyn_phase}
\end{figure}

\begin{figure}[H]
\centering
\includegraphics[width=\textwidth]{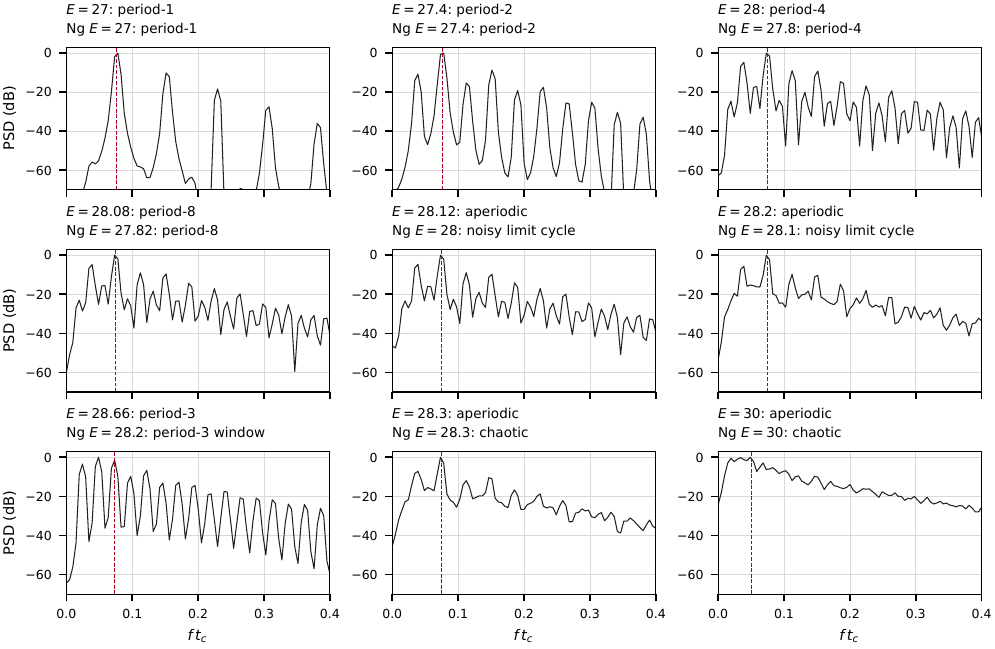}
\caption{Welch power spectra of $p_s(t)$ (16 segments, Hann window),
normalised to the peak; the dashed line marks the mean pulsation frequency
$1/\langle\Delta t_{\mathrm{pk}}\rangle$. Subharmonics appear at each period
doubling; the spectra of the noisy limit cycles and chaotic states are
broadband.}
\label{fig:dyn_spectra}
\end{figure}

\begin{figure}[H]
\centering
\begin{subfigure}[b]{\linewidth}\centering
  \includegraphics[width=\linewidth]{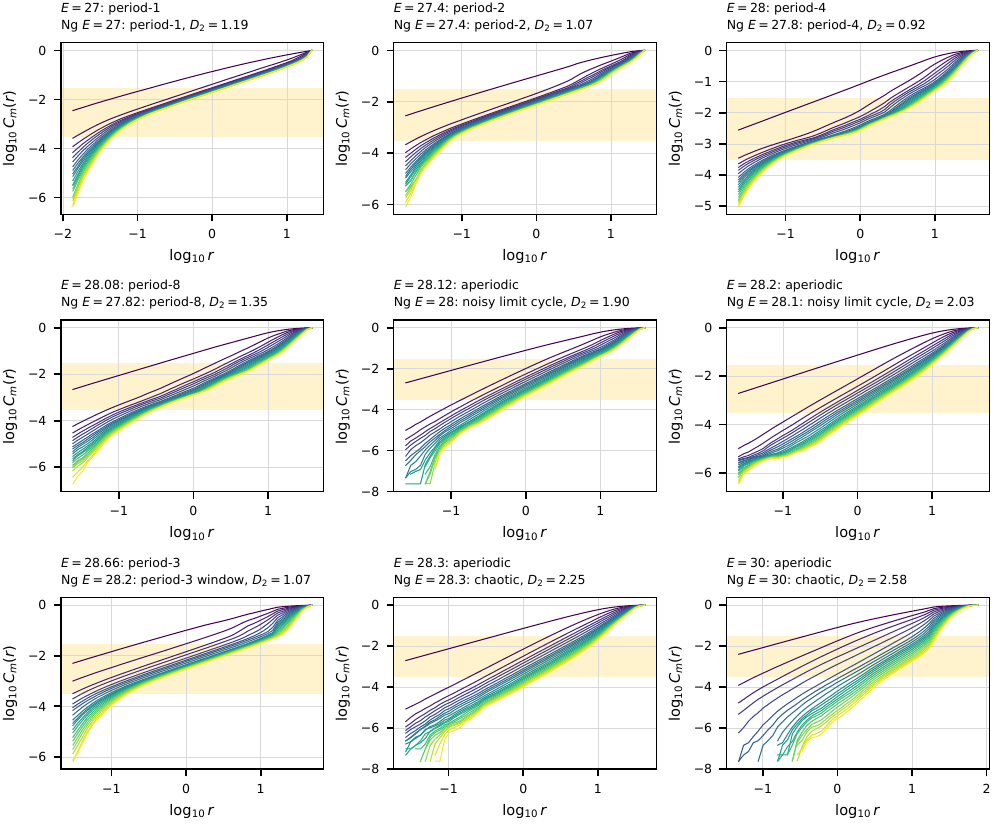}
  \caption{}
\end{subfigure}\\[10pt]
\begin{subfigure}[b]{\linewidth}\centering
  \includegraphics[width=0.5\linewidth]{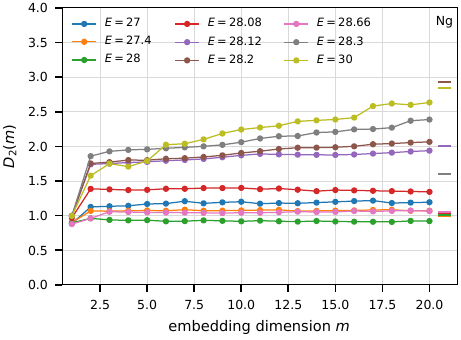}
  \caption{}
\end{subfigure}
\caption{Correlation dimension. (a) $\log_{10}C_m(r)$ for $m=1$--$20$
(light to dark), the shaded band the fitting range. (b) $D_2(m)$; the ticks
at the right edge are the values of \citet{AitAbderrahmane2011}. The periodic
attractors converge to $0.9$--$1.2$ by $m\approx4$; the estimates for the
non-periodic states are still increasing at $m=20$.}
\label{fig:dyn_d2}
\end{figure}

\section{Measurement of the cell width}
\label{app:cells}

A detonation cell is the diamond bounded by two trajectories of each
triple-point family, so its transverse size is the distance between adjacent
trajectories of the \emph{same} family. Measuring that distance directly is
what makes the measurement robust: a trajectory is a long continuous feature
of the maximum-pressure record, whereas an individual collision site may be
missed. A rule written on the sites instead---``the nearest site directly
above''---fails twice over on a sheared pattern, because a site whose
neighbour is not resolved contributes a double spacing, and because the site
that bounds the cell transversely is not the one directly above it. The field
data of the calculation were not retained, so the measurement is made on the
published raster of \cref{fig:twod} at the resolution at which it was drawn,
\SI{26.8}{px\per\milli\metre} after resampling to square pixels.

\begin{figure}[H]
\centering
\includegraphics[width=\textwidth]{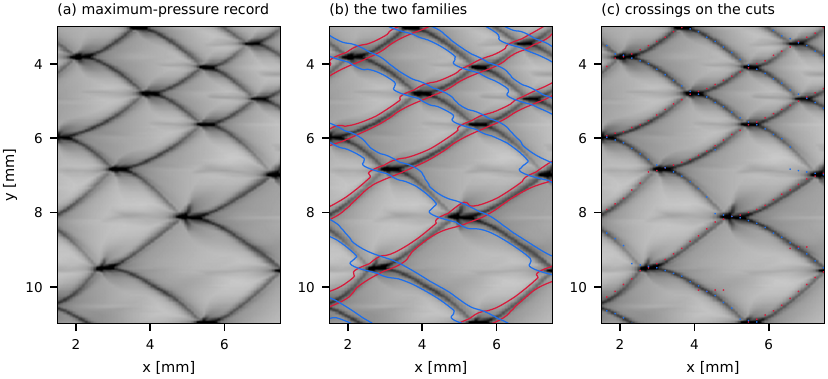}
\caption{Measuring the cell width, on a \SI{6}{\milli\metre} by
\SI{8}{\milli\metre} patch of the record. (a) The maximum-pressure record: the
dark lines are the triple-point trajectories. (b) The two families separated
by the oriented filters, red $+30$ degrees and blue $-25$ degrees; each
contour wraps one trajectory. (c) The crossings of those fields on the
vertical cuts; consecutive crossings of one colour differ by one cell width.}
\label{fig:cellmethod}
\end{figure}

\begin{enumerate}[leftmargin=1.8em,itemsep=3pt]
\item The raster is ridge filtered, so that the trajectories are positive and
  the background zero (\cref{fig:cellmethod}a).
\item A bank of oriented line filters from $-60$ to $+60$ degrees is applied.
  The two modal angles are the two families: here $+30$ and $-25$ degrees. The
  pattern is sheared, so they are not symmetric, which is why the vertical
  neighbour of a collision site is the wrong thing to measure.
\item Each family's response field is the maximum over a $\pm15$ degree band
  about its angle (\cref{fig:cellmethod}b). Each contour must wrap exactly one
  trajectory; that is the check that the separation is correct.
\item Along vertical cuts every \SI{0.25}{\milli\metre} the peaks of each
  field are that family's trajectories (\cref{fig:cellmethod}c), and
  consecutive differences are cell widths. 126 cuts give 1694 of them.
\end{enumerate}

For a sheared lattice the vertical spacing of same-family trajectories equals
the transverse size of the cell provided the two families have the same
streamwise step. The two families are therefore measured separately, and their
agreement---$2.35$ against \SI{2.17}{\milli\metre}, \SI{8}{\percent}---is the
test that this holds. Applied to the three soot foils published in Fig.~5 of
Ref.~\citep{Taileb2020}, the same procedure returns $1.90$, $1.50$ and
\SI{1.10}{\milli\metre} for single-step, three-step and detailed chemistry,
reproducing from the figures alone both the
\SIrange{0.9}{1.9}{\milli\metre} those authors quote and the ordering they
report; that is the calibration of the measurement against the reference, and
only the single-step panel, the model used here, enters the comparison of
\cref{sec:twod}. Two limits apply to any measurement taken from a published
figure: the rendering sets the smallest resolvable cell (23 pixels per
millimetre for the reference foil against 27 for ours, both ample at these
cell sizes), and the two foils need not correspond to the same stage of
propagation. Script: \path{measure_cell_size.py --taileb <reference PDF>}.

\end{document}